\pdfoutput=1
\PassOptionsToPackage{preserveurlmacro}{breakurl}
\documentclass[paper]{JFM-FLM_Au}

\usepackage{graphicx,xcolor,placeins,flafter,microtype}
\usepackage{booktabs}
\usepackage{etoolbox}
\usepackage{amsmath,amssymb}

\providecommand{\backsection}[2][]{\par\medskip\noindent\textbf{#1.} #2\par}
\newcommand{\kk}{\boldsymbol{k}}
\newcommand{\bv}[1]{\boldsymbol{#1}}
\newcommand{\dd}{\,\mathrm{d}}
\newcommand{\zhat}{\hat{\boldsymbol{z}}}
\newcommand{\DN}{\mathcal{D}_N}
\newcommand{\dec}{|_{\mathrm{dec}}}
\newcommand{\cF}{\mathcal{F}}
\newcommand{\cG}{\mathcal{G}}

\newcommand{\ii}{\mathrm{i}}

\newcounter{prop}
\newenvironment{hprop}[2]{\par\smallskip\noindent\refstepcounter{prop}\label{#1}\textit{Proposition~\theprop}\ (#2).\ \itshape\ignorespaces}{\par\smallskip}

\hypersetup{
  colorlinks=true,
  linkcolor=red,
  citecolor=black,
  urlcolor=blue,
  filecolor=blue,
  anchorcolor=blue,
  menucolor=blue,
  runcolor=blue
}

\lefttitle{G. Liu, J. C. McWilliams and M. R. Al Shehhi}
\righttitle{Eulerian-Doppler energy conservation and wave decay}

\title{Energy conservation and wave-decay transfers in an Eulerian-Doppler wave-current model}

\author{Guoqiang Liu\aff{1}, James C. McWilliams\aff{2} and Maryam R. Al Shehhi\aff{1}}

\affiliation{\aff{1}Department of Civil, Infrastructural and Environmental Engineering, Khalifa University of Science and Technology, Abu Dhabi, UAE\\
\aff{2}Department of Atmospheric and Oceanic Sciences, University of California, Los Angeles, CA 90095, USA}

\corresau{Guoqiang Liu, \href{mailto:guoqiang.liu@ku.ac.ae}{guoqiang.liu@ku.ac.ae}}

\makeatletter
\def\Hfooter{\hbox to\textwidth{\hfill{\cppagefont\thepage}}}
\apptocmd{\ps@titlepage}{%
 \def\@j@urnal{{\itshape Manuscript prepared for Journal of Fluid Mechanics}}%
 \let\@oddfoot\Hfooter\let\@evenfoot\Hfooter}{}{}
\apptocmd{\ps@headings}{\let\@oddfoot\Hfooter\let\@evenfoot\Hfooter}{}{}
\patchcmd{\@maketitle}{(Received xx; revised xx; accepted xx)}{\phantom{(Received xx; revised xx; accepted xx)}}{}{}
\makeatother
\hypersetup{pdftitle={Energy conservation and wave-decay transfers in an Eulerian-Doppler wave-current model},pdfauthor={Guoqiang Liu, James C. McWilliams and Maryam R. Al Shehhi}}

\begin{document}
\maketitle

\begin{abstract}
We consider the barotropic wave-current equations in which the Eulerian current \(\bv u\) evolves in Craik-Leibovich vortex-force form and the wave-action equation uses the same current in its Doppler shift. The wave frequency is then \(\omega_0=\sigma+\kk\cdot\bv u\), where \(\sigma\) is the intrinsic frequency and \(\kk\) is the wavevector. For this chosen model we establish two results. First, in the absence of wave decay the model has an exact local energy conservation law. Its energy density is the sum of the Eulerian current energy, the intrinsic wave energy, and the interaction energy \(I_E=\bv u\cdot\bv p\), where \(\bv p\) is the wave pseudomomentum. Second, when wave decay transfers all of the lost pseudomomentum locally to the current, energy conservation determines where the lost wave energy goes. Per unit of lost wave action, the unresolved motions receive \(\sigma-\kk\cdot\bv s\), not the full intrinsic energy \(\sigma\). Here \(\bv s=\bv p/D\) is the depth-mean Stokes drift and \(D\) is the water depth. The interaction energy links the two results. It adds the Doppler shift \(\kk\cdot\bv u\) to the wave energy, and it makes the power of a force \(\bv F\) on the current equal to \(\bv v\cdot\bv F\), where \(\bv v=\bv u+\bv s\) is the Lagrangian current. Exact barotropic solutions, wave-driven inertial oscillations, and leading-order planar-beach balances illustrate the transfers.
\end{abstract}


\section{Introduction}\label{sec:intro}

Surface waves and ocean currents exchange momentum and energy across scales ranging from the surf zone to the global ocean. Phase-averaged models represent this interaction by coupling spectral wave-action transport to wave-averaged equations for momentum and mass. Here we consider a widely used class of models. In these models the circulation equation evolves the Eulerian current in Craik-Leibovich vortex-force form, and the wave-action equation uses the same Eulerian current in its Doppler shift. We call the barotropic form of these equations the chosen model. Because its Doppler shift uses the Eulerian current, we also refer to it as the Eulerian-Doppler model.

An energetically consistent wave-current model must answer two related questions. First, does the chosen model have an exact local conservation law for the total energy, and if so, what are the energy density and the energy flux? Second, suppose that wave action is removed by breaking or damping. How must the lost wave momentum and energy be divided between the current and the unresolved motions, such as turbulence, so that momentum and energy remain conserved? We represent the unresolved motions by an energy reservoir that carries no mean momentum, and call it the bath. The answers to both questions depend on one term in the energy, the wave-current interaction energy $I_E=\bv u\cdot\bv p$, where $\bv u$ is the Eulerian current and $\bv p$ is the wave pseudomomentum per unit horizontal area.

The first question concerns how Eulerian and Lagrangian descriptions represent conservative wave-current interaction. The Eulerian current $\bv u$ is the wave-phase-averaged velocity at a fixed position, whereas the Lagrangian current (or mass-transport velocity) $\bv v=\bv u+\bv s$ also includes the Stokes drift $\bv s$ \citep{Stokes1847,LHS62}. In the barotropic model, $\bv s=\bv p/D$, where $D$ is the total water depth. Conservative wave-current models combine WKB wave-action transport \citep{Whitham65,BrethertonGarrett68} with wave-averaged momentum equations written in radiation-stress or Craik-Leibovich vortex-force form \citep{LHS64,CraikLeibovich76,MRL04,LRM07}. Whereas the Langmuir-circulation mechanism of \citet{Garrett76} relies on wave dissipation, \citet{CraikLeibovich76} showed that the conservative vortex force alone suffices to drive Langmuir cells. Generalised Lagrangian-mean (GLM) theory provides a displacement-based framework (i.e., with phase averaging in a Lagrangian reference frame) for describing wave-mean interactions \citep{AndrewsMcIntyre78,McIntyre81,Buhler14}. Variational and Hamiltonian methods provide a systematic route to wave-averaged dynamics and their conservation laws, within the general Euler-Poincar\'e and noncanonical Hamiltonian descriptions of ideal fluids \citep{HMR98,Morrison98}. \citet{Holm96} derived the ideal Craik-Leibovich equations with a prescribed Stokes drift from Hamilton's principle and gave their Lie-Poisson structure. \citet{GjajaHolm96} obtained self-consistent wave and mean-flow equations for internal waves in a rotating stratified fluid from a single averaged variational principle. Using a variational formulation with phase averaging in the Lagrangian frame, \citet{VY26} recently established exact momentum and energy conservation for a vertically resolved Craik-Leibovich model. In their model the velocity in the Doppler shift is a wavenumber-dependent vertical average of the Lagrangian current. Their conserved energy contains the kinetic energy of the Lagrangian current. \citet{CzeschelEden23} keep the Craik-Leibovich equations, which are phase-averaged in the Eulerian frame, but likewise recommend the Lagrangian energy budget for the coupling of wave and circulation models. Theirs is a choice of velocity variable, not of averaging frame. They find the Eulerian budget, with its product of the Eulerian current and the Stokes drift, physically difficult to interpret. Budgets of the Lagrangian kinetic energy close readily, because $\tfrac12D|\bv v|^2=\tfrac12D|\bv u|^2+\bv u\cdot\bv p+\tfrac12D|\bv s|^2$ carries the product of the Eulerian current and the Stokes transport inside the kinetic energy of the current. The vortex-force theory, by contrast, was developed to assess the effects of a given wave field on the current \citep{CraikLeibovich76,MRL04}. In that setting the energy of the waves does not have to be followed, and the energy that the Doppler shift gives each unit of action stays implicit. Without it, the energy exchanges between the waves and the current do not appear consistently ordered in size. Here we establish the corresponding conservation law for the chosen model and extend the analysis to include wave dissipation. The Eulerian form used in coupled models is therefore also conservative. Its interaction energy $I_E$ is the product of the Eulerian current and the Stokes transport, and it is the Doppler part of the wave energy. The conserved energy differs from that of the Lagrangian form only by the kinetic energy of the Stokes drift, which is of fourth order in the wave steepness (\S\,\ref{sec:averages}).

Eulerian quasi-linear theory (QLT) and related asymptotic models based on fixed-position wave averaging instead evolve the Eulerian current $\bv u$ in vortex-force form and use the Eulerian Doppler frequency
\[
\omega_0=\sigma+\kk\cdot\bv u
\]
in the wave-action equation, where $\sigma$ is the intrinsic frequency and $\kk$ is the horizontal wavevector \citep{MRL04,Smith06,LRM07,Uchiyama10,McW22}. Previous studies have derived energy-conversion relations for such Eulerian formulations and shown that the total energy contains wave-current cross terms \citep{LRM07}. The quasi-linear theory of \citet{McW22} gives the conversion of kinetic energy from the current to the waves, integrated over a horizontally periodic domain under a rigid lid. For irrotational mean flow in one horizontal dimension, \citet{Whitham62} showed that the averaged equations conserve an energy whose density contains the product of the Eulerian mean velocity and the wave momentum. What has not been shown is whether the chosen model has an exact local energy conservation law with a rotational current in vortex-force form, planetary rotation, and a wave spectrum. The model retains wave quantities only to leading order $O(\epsilon^2)$ in the wave steepness $\epsilon$.

The second question arises when surface waves attenuate or break: if wave dissipation conserves horizontal momentum within the water column, the loss of wave pseudomomentum produces a force on the mean flow \citep{LH53,LH69,Buhler00,Weber01,Smith06}. This momentum transfer contributes to alongshore-current generation, vorticity production by finite-length breaking crests, and other aspects of surf-zone circulation \citep{LHS64,LH70,Dingemans87,McIntyreNorton90,Peregrine98}. In vortex-force circulation models, wave dissipation therefore exerts a force on the current equal to the rate of loss of wave pseudomomentum \citep{MRL04,Restrepo07,Uchiyama10,McW22,McW26}. This force also does work on the current, so that wave dissipation transfers energy as well as momentum. Some ocean models, in contrast, supply the breaking-wave energy loss directly to a turbulent-kinetic-energy equation or its surface boundary condition \citep{CraigBanner94,Sullivan07}, consistent with observations of enhanced near-surface dissipation beneath breaking waves \citep{Terray96}. Energy budgets for forced and dissipative wave-mean interaction have recently been analysed in a Lagrangian-mean shallow-water framework \citep{MaitlandDaviesBuhler23}. \citet{VY26} allow generic sources and sinks of wave action in their energy balance but do not specify a dissipation model. In Eulerian vortex-force models and coupled wave-current models, however, the force on the current and the energy input to the unresolved motions are usually prescribed through separate parameterisations \citep{WAMDI88,Tolman91,Komen94,Uchiyama10,Kumar12,Breivik15}. We show that they cannot be prescribed independently. The loss of action removes wave energy $\omega_0$ per unit action. The force $\bv F$ on the current does work at the rate $\bv v\cdot\bv F$, where $\bv v$ is the Lagrangian current. Total energy is conserved only if the unresolved motions receive the difference.

In this paper, we answer both questions for the chosen model. The role of the interaction energy can be stated simply. Let $H_0$ be the total energy of the chosen model, $N$ the wave-action spectrum, and $\bv m=D\bv u$ the depth-integrated momentum of the Eulerian current. Removing action at fixed current changes $H_0$ by $\omega_0=\sigma+\kk\cdot\bv u$ per unit action, and the Doppler term $\kk\cdot\bv u$ comes from $I_E$. Adding momentum to the current at fixed action changes $H_0$ by $\bv v=\bv u+\bv s$ per unit momentum, and the Stokes drift $\bv s$ also comes from $I_E$. In terms of the variational derivatives of $H_0$,
\[
\frac{\delta H_0}{\delta N}=\omega_0,\qquad
\frac{\delta H_0}{\delta\bv m}=\bv u+\bv s=\bv v.
\]
When each spectral component gives its lost pseudomomentum locally to the current, energy conservation leaves only one possible energy input to the bath, $\beta_0=\omega_0-\kk\cdot\bv v=\sigma-\kk\cdot\bv s$ per unit lost action. For comparison, we also consider the barotropic model whose Doppler shift uses the Lagrangian current $\bv v$, which has the Doppler and kinetic-energy structure of \citet{VY26}. In that model the bath receives the full intrinsic energy, $\beta_1=\sigma$. The difference $-\kk\cdot\bv s$ is $O(\epsilon^2)$ relative to $\sigma$. It is nevertheless of the same order as the kinetic energy that the decaying waves give to the current, so it cannot be neglected in the energy budget of the current. It is an exact property of the chosen model. We do not claim a complete fourth-order energy budget for the underlying free-surface flow \citep{Zakharov68,Krasitskii94}. A companion paper \citep{LM26b} extends both results to depth-resolved currents under a free surface.

The paper is organised as follows. Section~\ref{sec:model} defines the chosen model and distinguishes its Eulerian and Lagrangian momentum representations. Section~\ref{sec:conservation} proves the conservation laws and shows that the division of the lost wave energy is unique when the lost wave pseudomomentum is deposited in the current. It also examines the consequences for circulation and potential vorticity. Section~\ref{sec:inertial} presents exact barotropic solutions and wave-driven inertial oscillations following the constructions of \citet{Hasselmann70} and \citet{VY26}. Section~\ref{sec:beach} applies the theory to wave set-down, set-up, and alongshore-current generation on a planar beach. Section~\ref{sec:discussion} discusses the general form of this result, its implications for coupled wave-current models, and the extension to three-dimensional models. Appendix~\ref{sec:structure} shows that the governing equations can also be written with a Poisson bracket for the conservative terms and a metric bracket for the decay terms.

\section{The model}\label{sec:model}

We consider surface gravity waves interacting with a depth-uniform current and a free surface in water of constant reference density $\rho_0$. Our chosen model combines spectral WKB wave-action transport \citep{Whitham65,BrethertonGarrett68,Komen94} with depth-integrated Craik-Leibovich dynamics \citep{LHS62,CraikLeibovich76,MRL04,LRM07,Uchiyama10,McW22}. The bottom is flat in \S\S\,\ref{sec:model} to \ref{sec:inertial}. Section~\ref{sec:beach} extends the equations to slowly varying bathymetry.

The wave-action description requires weak rotation, $|f|/\sigma\ll1$, slow modulation, $1/(\kappa\ell)\ll1$ and $V/(\ell\sigma)\ll1$, and small wave steepness $\epsilon=a\kappa\ll1$. Here $\kappa=|\kk|$ is the wavenumber magnitude, $\sigma$ is the intrinsic frequency, $a$ is a representative wave amplitude, and $V$ is a characteristic current speed. The length $\ell$ is the horizontal scale of variations in depth, current, and wave spectrum. The waves obey the linear finite-depth dispersion relation, and intrinsic wave energy and pseudomomentum are retained at leading $O(\epsilon^2)$. The prescribed action sink $\DN\ge0$ represents wave attenuation that conserves horizontal momentum within the water column. These assumptions apply throughout unless stated otherwise. We take the model equations as given and do not examine the distinguished limits of these parameters. The conservation laws of \S\,\ref{sec:conservation} are exact properties of the model equations, for any values of the parameters, whereas the accuracy of the model as an approximation of the free-surface flow rests on the asymptotic theory from which its parts are taken \citep{MRL04,McW22}.

\subsection{State variables and Eulerian model energy}\label{sec:state}

Let $\bv x=(x,y)$ denote horizontal position and $\kk=(k_x,k_y)$ the horizontal wavevector. The prognostic state is $(\bv u,\eta,N,e_b)$. Here $\bv u$ is the Eulerian current, $\eta$ is the wave-averaged free-surface elevation, and $N$ is the wave-action spectrum. The bath energy $e_b$ is the energy of the unresolved motions per unit horizontal area. For rest depth $h$, the total water depth is $D=h+\eta>0$. All energies, momentum densities, forces, and stresses below are divided by $\rho_0$.

The action spectrum $N(\bv x,\kk,t)$ is a density with respect to $\dd\kk=\dd k_x\dd k_y$ and has units $\mathrm{m^5\,s^{-1}}$, so $\sigma N$ is the intrinsic wave-energy density per unit horizontal and wavevector area. An initial directional spectrum specifies $N$, after which the action equation determines its evolution. The bath energy $e_b$ has units $\mathrm{m^3\,s^{-2}}$ (physical energy per unit horizontal area divided by $\rho_0$). It records the energy that has left the waves and the current. It carries no momentum and does not act back on the waves or the current. What becomes of it afterwards, through turbulent transport, mixing, and viscous dissipation, is the subject of a turbulence closure and is not modelled here. We assume smooth fields, finite energy and momentum integrals, vanishing spectral boundary fluxes (for example, compact support bounded away from $\kk=\bv0$), and periodic or sufficiently decaying horizontal boundary conditions.

The Eulerian current momentum per unit horizontal area is $\bv m=D\bv u$. The wave pseudomomentum equals the depth-integrated Stokes transport, defining the depth-mean Stokes drift $\bv s$ and the Lagrangian current $\bv v$:
\begin{equation}
\bv p=\int\kk N\dd\kk,\qquad
\bv s=\frac{\bv p}{D},\qquad
\bv v=\bv u+\bv s .
\label{eq:ps}
\end{equation}
Thus $D\bv v=\bv m+\bv p$ is both the total volume flux and the total horizontal momentum density of the barotropic system.

For gravitational acceleration $g$, the intrinsic frequency is $\sigma=(g\kappa\tanh\kappa D)^{1/2}$ and the intrinsic group velocity is
\[
\bv c_g=\nabla_{\kk}\sigma=c_g\frac{\kk}{\kappa},
\qquad
c_g=\frac{\partial\sigma}{\partial\kappa}
=\frac{\sigma}{2\kappa}
\left[1+\frac{2\kappa D}{\sinh(2\kappa D)}\right].
\]
The depth dependence of the intrinsic wave energy defines the finite-depth wave-pressure head
\begin{equation}
\begin{aligned}
W_h&=\int N\,\frac{\partial\sigma}{\partial D}\dd\kk
=\int\frac{\kappa\sigma N}{\sinh(2\kappa D)}\dd\kk\\
&=\frac{1}{D}\int
\left(c_g-\frac{\sigma}{2\kappa}\right)\kappa N\dd\kk .
\end{aligned}
\label{eq:Wh_def}
\end{equation}
For linear waves, $W_h=\tfrac12\langle|\bv u'_w(-h)|^2\rangle$ is one half of the mean-square wave orbital velocity at the bottom. We also define the Eulerian Bernoulli function, relative vorticity, absolute-vorticity vector, and potential vorticity:
\[
B=g\eta+\tfrac12|\bv u|^2,\qquad
\zeta=\zhat\cdot\nabla\times\bv u,\qquad
\bv\zeta_a=(\zeta+f)\zhat,\qquad
q_{\rm pv}=\frac{\zeta+f}{D},
\]
with constant Coriolis parameter $f$.

The density-normalised energy per unit horizontal area consists of the Eulerian current energy $E_c$, the intrinsic wave energy $E_{\rm int}$, and the wave-current interaction energy $I_E$:
\begin{equation}
E_c=\tfrac12D|\bv u|^2+\tfrac12g\eta^2,\qquad
E_{\rm int}=\int\sigma N\dd\kk,\qquad
I_E=\bv u\cdot\bv p=D\bv u\cdot\bv s ,
\label{eq:energies_primary}
\end{equation}
giving the total energy of the chosen model,
\begin{equation}
H_0=\int\big(E_c+E_{\rm int}+I_E+e_b\big)\dd\bv x .
\label{eq:H0_primary}
\end{equation}
The intrinsic and interaction energies combine as
\[
E_{\rm int}+I_E
=\int(\sigma+\kk\cdot\bv u)N\dd\kk
=\int\omega_0N\dd\kk,
\]
where $\omega_0=\sigma+\kk\cdot\bv u$ is the Eulerian Doppler frequency. This sum is the classical $O(\epsilon^2)$ wave-energy density in a medium moving with $\bv u$ \citep{Whitham65,BrethertonGarrett68}.

In the independent state variables $(\bv m,N,D,e_b)$, the Eulerian kinetic and interaction energies combine as
\begin{equation}
\tfrac12D|\bv u|^2+\bv u\cdot\bv p
=\frac{\bv m\cdot(\bv m+2\bv p)}{2D}
=\frac{|\bv m+\bv p|^2}{2D}
-\frac{|\bv p|^2}{2D}.
\label{eq:kinetic_H0}
\end{equation}
The first term depends on $\bv m+\bv p=D\bv v$, whereas the second depends on $\bv p$ alone. The terms $\tfrac12g(D-h)^2$, $E_{\rm int}$, and $e_b$ are independent of $\bv m$. Varying $H_0$ with respect to each independent variable while holding the others fixed gives
\begin{equation}
\frac{\delta H_0}{\delta\bv m}=\bv v,\qquad
\frac{\delta H_0}{\delta N}=\omega_0
=\sigma+\kk\cdot\bv u,\qquad
\frac{\delta H_0}{\delta D}=\Pi_0,\qquad
\frac{\delta H_0}{\delta e_b}=1 ,
\label{eq:H0_derivs}
\end{equation}
where
\begin{equation}
\Pi_0
=g\eta+W_h-\tfrac12|\bv v|^2+\tfrac12|\bv s|^2
=g\eta+W_h-\tfrac12|\bv u|^2-\bv u\cdot\bv s .
\label{eq:Pi0}
\end{equation}
The derivative $\delta H_0/\delta\bv m=\bv v$ means that, at fixed $N$ and $D$, a change $\delta\bv m$ in the current momentum changes the energy by $\bv v\cdot\delta\bv m$. Thus a force $\bv F$ applied to the Eulerian momentum equation contributes power $\bv v\cdot\bv F$, rather than $\bv u\cdot\bv F$. Section~\ref{sec:bath} combines this power with the energy removed by the simultaneous action loss.

To compare the chosen model with a barotropic model whose Doppler shift uses the Lagrangian current, define the kinetic energy of the depth-mean Stokes drift, which we call the Stokes self-energy,
\begin{equation}
E_S=\tfrac12D|\bv s|^2=\frac{|\bv p|^2}{2D},
\label{eq:ES_def}
\end{equation}
which is $O(\epsilon^4)$ at fixed $\kappa D$ because $\bv s=O(\epsilon^2)$ and satisfies $\tfrac12D|\bv v|^2=\tfrac12D|\bv u|^2+I_E+E_S$. We write the energies of the two models as
\begin{equation}
H_\lambda=H_0+\lambda\int E_S\dd\bv x
=\int\big(E_c+E_{\rm int}+I_E+\lambda E_S+e_b\big)\dd\bv x,
\qquad \lambda\in\{0,1\}.
\label{eq:H}
\end{equation}
Here $\lambda\in\{0,1\}$ is a label for two models, not a continuous interpolation parameter. The value $\lambda=0$ denotes the chosen model, and the subscript $0$ on $H_0$, $\omega_0$, $\Pi_0$, and $\beta_0$ refers to it. The value $\lambda=1$ denotes the comparison model, whose Doppler shift uses the Lagrangian current $\bv v$ and which we call the Lagrangian-Doppler model. Because $E_S$ depends on $N$ and $D$ but not on $\bv m$, the derivative of the energy with respect to $\bv m$ is the Lagrangian current $\bv v$ in both models:
\begin{equation}
\frac{\delta H_\lambda}{\delta\bv m}=\bv v,\qquad
\frac{\delta H_\lambda}{\delta N}=\omega_\lambda,\qquad
\frac{\delta H_\lambda}{\delta D}=\Pi_\lambda,\qquad
\frac{\delta H_\lambda}{\delta e_b}=1 ,
\label{eq:derivs}
\end{equation}
with Doppler frequencies and pressure potentials
\begin{equation}
\omega_\lambda
=\sigma+\kk\cdot(\bv u+\lambda\bv s)
=\sigma+\kk\cdot\bv v-(1-\lambda)\kk\cdot\bv s,
\label{eq:omega}
\end{equation}
\begin{equation}
\Pi_\lambda
=g\eta+W_h-\tfrac12|\bv v|^2
+\tfrac12(1-\lambda)|\bv s|^2
=\Pi_0-\tfrac12\lambda|\bv s|^2 .
\label{eq:Pi}
\end{equation}
Thus, a different $\lambda$ value changes the model energy, wave frequency, and pressure potential, but not the momentum variable $\bv m=D\bv u$ or the derivative $\delta H_\lambda/\delta\bv m=\bv v$.

\subsection{Governing PDEs}\label{sec:pdes}

Let $\DN(\bv x,\kk,t)\ge0$ denote the prescribed spectral action-loss rate, with $\DN=0$ wherever $N=0$, and restrict attention to decay laws that preserve $N\ge0$. This includes linear damping $\DN=\gamma(\bv x,\kk,t)N$ ($\gamma\ge0$), depth-limited breaking, or any other attenuation, provided that the associated horizontal momentum remains within the water column. Processes that exchange momentum with external reservoirs, such as current bottom drag, vegetation drag \citep{McW23}, and wind input, require additional terms in the momentum and energy budgets. Let $\bv F$ denote the corresponding force on the Eulerian current and $Q_b$ the rate of energy input to the bath. Both are density normalised and defined per unit horizontal area ($[\bv F]=\mathrm{m^2\,s^{-2}}$ and $[Q_b]=\mathrm{m^3\,s^{-3}}$).

The governing equations follow from wave-phase averaging and depth-integrating the constant-density free-surface equations of motion under the WKB and weak-wave scalings stated above \citep{LHS62,MRL04,LRM07,McW22}. Wave dissipation is represented by the action loss $\DN$. Wave-ray asymptotics yields the spectral wave-action equation \eqref{eq:A}, with ray velocities that contain the Eulerian Doppler shift \citep{Whitham65,BrethertonGarrett68}. Exact vertical integration of incompressibility and the kinematic boundary conditions yields the mass continuity equation \eqref{eq:M}, in which the total transport is $D\bv v=\bv m+\bv p$. Depth-averaging the phase-averaged momentum balance yields the barotropic Craik-Leibovich equation \eqref{eq:U} for the Eulerian current, to which the wave-decay acceleration $\bv F/D$ is added. Equation~\eqref{eq:U} is written with the pressure potential $\Pi_0$, and \S\,\ref{sec:eulerian} shows that it is algebraically identical to the standard vortex-force and Bernoulli-function form.

In the chosen model, the governing equations are
\begin{subequations}\label{eq:AUMB}
\begin{align}
&\text{(A)}\quad
\partial_tN
+\nabla_{\bv x}\cdot\big(N\nabla_{\kk}\omega_0\big)
-\nabla_{\kk}\cdot\big(N\nabla_{\bv x}\omega_0\big)
=-\DN,
\label{eq:A}\\
&\text{(U)}\quad
\partial_t\bv u
+(\bv v\cdot\nabla)\bv u
+(\nabla\bv v)\cdot\bv u
+f\zhat\times\bv v
+\nabla\Pi_0
=\frac{\bv F}{D},
\label{eq:U}\\
&\text{(M)}\quad
\partial_t\eta+\nabla\cdot(D\bv v)=0,
\label{eq:M}\\
&\text{(B)}\quad
\partial_te_b=Q_b.
\label{eq:B}
\end{align}
\end{subequations}
Here $[(\nabla\bv v)\cdot\bv u]_j=u_l\,\partial_jv_l$, with summation over repeated horizontal Cartesian indices. In \eqref{eq:B} the bath energy remains where it is deposited. If it were instead advected with $\bv v$ (as in some closure models), so that $\partial_te_b+\nabla\cdot(e_b\bv v)=Q_b$, the energy flux would gain the term $e_b\bv v$ and the decay sources would be unchanged. Equation~\eqref{eq:A} transports wave action with physical-space ray velocity $\dot{\bv x}=\nabla_{\kk}\omega_0=\bv c_g+\bv u$ and refraction rate $\dot{\kk}=-\nabla_{\bv x}\omega_0$. For $\lambda\in\{0,1\}$, the ray velocity is $\nabla_{\kk}\omega_\lambda=\bv c_g+\bv u+\lambda\bv s$.

We assume that each spectral component transfers all of its lost pseudomomentum locally to the current, and that the remaining energy goes to the bath. The sources that conserve momentum and energy are then
\begin{equation}
\bv F=\int\kk\DN\dd\kk,\qquad
Q_b=\int\beta_0\DN\dd\kk,\qquad
\beta_0=\omega_0-\kk\cdot\bv v
=\sigma-\kk\cdot\bv s .
\label{eq:sources}
\end{equation}
Replacing $(\omega_0,\Pi_0,\beta_0)$ with $(\omega_\lambda,\Pi_\lambda,\beta_\lambda)$, where
\begin{equation}
\beta_\lambda
=\omega_\lambda-\kk\cdot\bv v
=\sigma-(1-\lambda)\kk\cdot\bv s ,
\label{eq:sources_lambda}
\end{equation}
gives the corresponding system for $\lambda\in\{0,1\}$. Section~\ref{sec:conservation} derives these sources and shows that, for each wavevector separately, they are the only ones that conserve momentum and energy.

\subsection{Eulerian and Lagrangian momentum representations}
\label{sec:averages}

The equations evolve the Eulerian current $\bv u$, while the Lagrangian current $\bv v=\bv u+\bv s$ transports mass, advects and stretches $\bv u$ in \eqref{eq:U}, and enters the Coriolis force. Combining the current equation with mass continuity gives the flux-form Eulerian momentum balance for $\bv m=D\bv u$:
\begin{equation}
\partial_t(D\bv u)
+\nabla\cdot(D\bv v\otimes\bv u)
+D(\nabla\bv v)\cdot\bv u
+f\zhat\times(D\bv v)
+D\nabla\Pi_\lambda
=\bv F .
\label{eq:Du_mom}
\end{equation}
Here $[\nabla\cdot(\bv a\otimes\bv b)]_j=\partial_i(a_i b_j)$. Multiplying the action equation by $\kk$ and integrating over wavevector gives the wave-pseudomomentum balance
\begin{equation}
\partial_t\bv p
+\nabla\cdot\bv R_w
+D(\nabla\bv u+\lambda\nabla\bv s)\cdot\bv s
+W_h\nabla D
=-\bv F,
\qquad
\bv R_w
=\int(\nabla_{\kk}\omega_\lambda)\otimes\kk\,N\dd\kk ,
\label{eq:p_mom}
\end{equation}
where $\bv R_w$ is the wave-pseudomomentum flux tensor. Wave decay removes wave pseudomomentum at the rate $\bv F$ and adds it to the Eulerian current at the same rate.

Adding \eqref{eq:Du_mom} and \eqref{eq:p_mom} eliminates the internal force $\bv F$ and yields the radiation-stress balance for the total momentum $D\bv v=D\bv u+\bv p$:
\begin{equation}
\begin{aligned}
\partial_t(D\bv v)
&+\nabla\cdot\big(
D\bv u\otimes\bv u
+\bv u\otimes\bv p
+\bv p\otimes\bv u
+\lambda D\bv s\otimes\bv s
+\bv S_w\big)\\
&+f\zhat\times(D\bv v)
+gD\nabla\eta
=\bv0 ,
\end{aligned}
\label{eq:Dv_mom}
\end{equation}
where $\bv S_w=\int(\bv c_g\otimes\kk)N\dd\kk+W_hD\bv I$ is the linear wave radiation-stress tensor \citep{LHS64} and $\bv I$ is the horizontal identity tensor. Dividing \eqref{eq:Dv_mom} by $D$ using mass continuity gives the velocity form for the Lagrangian current $\bv v$:
\begin{equation}
\partial_t\bv v
+(\bv v\cdot\nabla)\bv v
+f\zhat\times\bv v
+g\nabla\eta
=-\frac{1}{D}\nabla\cdot
\big[\bv S_w-D(1-\lambda)\bv s\otimes\bv s\big].
\label{eq:v_mom}
\end{equation}

Equations~\eqref{eq:Du_mom} to \eqref{eq:v_mom} distinguish a change of momentum representation from a change of model. At fixed $\lambda$, the barotropic transport relation
\begin{equation}
D\bv v=D\bv u+\bv p
\label{eq:transport}
\end{equation}
is an invertible change of barotropic variables. The Eulerian current $\bv u$ satisfies the vortex-force equation \eqref{eq:Du_mom}, in which the decay force $\bv F$ appears explicitly. The Lagrangian current $\bv v$ satisfies the total-momentum equation \eqref{eq:v_mom}, in which this internal force cancels.
The two currents therefore describe one model in two sets of variables. What changes the model is the current in the Doppler shift, selected by $\lambda$. Changing it changes the wave frequency, the conserved energy, and the bath input together (Table~\ref{tab:conventions}).

Different models based on Eulerian- or Lagrangian-frame phase averaging are dynamically analogous but not isomorphic \citep{AndrewsMcIntyre78}. This is a separate issue from the choice of velocity variable (i.e., the choice of $\lambda$). For the barotropic transports the two averages agree at leading order in the wave steepness, that is, at $O(\epsilon^2)$. The Eulerian mass flux integrated up to the moving surface equals the depth integral of the Lagrangian-mean velocity \citep{LHS62}, and \eqref{eq:transport} expresses this equality.

\begin{table}
\centering
\begin{tabular}{lll}
\toprule
& Eulerian Doppler ($\lambda=0$) & Lagrangian Doppler ($\lambda=1$)\\
\midrule
Wave frequency & $\omega_0=\sigma+\kk\cdot\bv u$ & $\omega_1=\sigma+\kk\cdot\bv v$\\
Conserved energy & $H_0$ & $H_1=H_0+\int E_S\dd\bv x$\\
Energy derivative $\delta H_\lambda/\delta\bv m$ & $\bv v$ & $\bv v$\\
Bath input per unit lost action & $\beta_0=\sigma-\kk\cdot\bv s$ & $\beta_1=\sigma$\\
\bottomrule
\end{tabular}
\caption{Comparison of the chosen model ($\lambda=0$) and the Lagrangian-Doppler comparison model ($\lambda=1$) at the same instantaneous state $(\bv u,\eta,N,e_b)$. Both models evolve the Eulerian momentum $\bv m=D\bv u$, and in both the derivative $\delta H_\lambda/\delta\bv m$ is the Lagrangian current $\bv v=\bv u+\bv s$. Both models use Eulerian phase averages and differ only in the velocity used in the Doppler shift.}
\label{tab:conventions}
\end{table}

The two Doppler frequencies differ by $\omega_1-\omega_0=\kk\cdot\bv s$. For a monochromatic linear wave of height $H_w=2a$ and intrinsic energy $E_{\rm int}=\tfrac18gH_w^2$,
\begin{equation}
\frac{\kk\cdot\bv s}{\sigma}
=\frac{\kappa H_w^2}{8D\tanh(\kappa D)}
=\frac18\left(\frac{H_w}{D}\right)^2
\frac{\kappa D}{\tanh(\kappa D)}
\ge\frac18\left(\frac{H_w}{D}\right)^2 .
\label{eq:size}
\end{equation}
The ratio approaches the lower bound in shallow water. In deep water it becomes $\kappa a^2/(2D)=\epsilon^2/(2\kappa D)$, since $H_w=2a$ and $\epsilon=a\kappa$. In shallow water it is approximately $1\%$ to $2\%$ for a narrow-band random wave field with root-mean-square height $H_{\rm rms}/D$ between $0.3$ and $0.4$ ($E_{\rm int}=\tfrac18gH_{\rm rms}^2$), and approximately $8\%$ for a monochromatic wave with $H_w/D=0.8$.
These cases differ as follows. A monochromatic wave train has one wavevector and one height $H_w$, and a wave packet is such a train with a slowly varying envelope. A narrow-band random wave field is a sea state whose spectrum is concentrated near one wavevector but whose wave heights vary from wave to wave. Its energy is set by the root-mean-square height $H_{\rm rms}$, and in a surf zone only a fraction of its waves break at a given depth, so that $H_{\rm rms}/D$ is smaller than the breaker index of a single wave \citep{ThorntonGuza83}. In the action equation all three are spectra concentrated near one wavevector, and their integrals over $\kk$ reduce to those of a single component \citep{Whitham65,Lighthill70}. They differ only in the wave height that sets the action. For current speed $V$ and phase speed $C_p=\sigma/\kappa$, $I_E/E_{\rm int}=O(V/C_p)$, whereas
\begin{equation}
\frac{E_S}{E_{\rm int}}
=\frac12\frac{\kk\cdot\bv s}{\sigma}
=\frac{\epsilon^2}{4\kappa D\tanh(\kappa D)} .
\label{eq:ES}
\end{equation}
The Stokes self-energy $E_S$ is $O(\epsilon^4)$ at fixed $\kappa D$. The energy $H_0$ is the exact invariant of the chosen model, but it is not a complete fourth-order energy of the free-surface flow. A complete fourth-order energy would also contain finite-amplitude frequency corrections, bound harmonics, and broadband quartic correlations \citep{Zakharov68,Krasitskii94}. Retaining $E_S$ in $H_1$ does not make the Lagrangian-Doppler model more accurate. It defines a different model, whose Doppler shift uses $\bv v$. The other fourth-order energies would add amplitude-dependent corrections to the frequency $\delta H_\lambda/\delta N$, and both models omit them.

\subsection{Craik-Leibovich vortex-force and Bernoulli-function form}
\label{sec:eulerian}

Using the vector identity
\begin{equation}
(\bv v\cdot\nabla)\bv u
+(\nabla\bv v)\cdot\bv u
=\zeta\zhat\times\bv v+\nabla(\bv u\cdot\bv v)
\label{eq:identity}
\end{equation}
and $\bv u\cdot\bv v-\tfrac12|\bv v|^2=\tfrac12|\bv u|^2-\tfrac12|\bv s|^2$, the gradient term in \eqref{eq:identity} combines with $\Pi_\lambda$ to give the vortex-force Bernoulli function
\begin{equation}
\Pi_{{\rm VF},\lambda}
=\bv u\cdot\bv v+\Pi_\lambda
=B+W_h-\tfrac12\lambda|\bv s|^2
=g\eta+\tfrac12|\bv u|^2+W_h
-\tfrac12\lambda|\bv s|^2 .
\label{eq:Pi_VF}
\end{equation}
Equation~\eqref{eq:U} then takes the Craik-Leibovich vortex-force form
\begin{equation}
\partial_t\bv u
+\bv\zeta_a\times\bv v
+\nabla\Pi_{{\rm VF},\lambda}
=\frac{\bv F}{D}.
\label{eq:VF}
\end{equation}
Here $\zeta\zhat\times\bv s$ and $f\zhat\times\bv s$ are the conservative Stokes vortex force and Stokes-Coriolis acceleration \citep{CraikLeibovich76,Hasselmann70}, $B+W_h$ combines the Eulerian Bernoulli function and the finite-depth wave-pressure head, and $\bv F/D$ is the dissipative acceleration.
For the chosen model ($\lambda=0$), $\Pi_{{\rm VF},0}=B+W_h$ contains no term quadratic in the Stokes drift. Its wave part $W_h$ is the head of the quasi-static set-down $-W_h/g$ of \citet{MRL04} and \citet{Uchiyama10} (\S\,\ref{sec:beachsetting}). Here $\eta$ is the total wave-averaged free-surface elevation. It is not split into a wave set-down and a remainder, so the wave-pressure head $W_h$ appears explicitly in $\nabla(g\eta+W_h)$.

\section{Conservation laws and wave-decay transfers}
\label{sec:conservation}

We derive the conservation laws and wave-decay transfers directly from the governing PDEs.

\subsection{Action, mass, and momentum}
\label{sec:actionmass}\label{sec:impulse}

Because the phase-space ray velocity $(\nabla_{\kk}\omega_\lambda, -\nabla_{\bv x}\omega_\lambda)$ is divergence free in $(\bv x,\kk)$ space, integrating the action equation gives
\begin{equation}
\frac{\mathrm d}{\mathrm dt}
\iint N\dd\kk\dd\bv x
=-\iint\DN\dd\kk\dd\bv x .
\label{eq:actionloss}
\end{equation}
Mass continuity \eqref{eq:M} conserves the total water volume $\int D\dd\bv x$ on a periodic domain. On an unbounded constant-depth domain, the corresponding finite invariant is the surface-volume anomaly $\int\eta\dd\bv x$, provided the far-field volume flux $D\bv v$ vanishes sufficiently rapidly.

Let the subscript ${\rm dec}$ denote tendencies produced by the decay sources alone. At fixed horizontal position, the action, Eulerian-momentum, and wave-pseudomomentum equations give
\begin{equation}
\partial_t\bv p\dec
=-\int\kk\DN\dd\kk
=-\bv F,\qquad
\partial_t(D\bv u)\dec=\bv F,
\label{eq:ploss_first}
\end{equation}
and hence
\begin{equation}
\partial_t(D\bv v)\dec
=\partial_t(D\bv u+\bv p)\dec
=\bv0 .
\label{eq:ploss}
\end{equation}
Since $\partial_tD\dec=0$, these momentum tendencies are equivalent to
\begin{equation}
\partial_t\bv u\dec=\frac{\bv F}{D},\qquad
\partial_t\bv s\dec=-\frac{\bv F}{D},\qquad
\partial_t\bv v\dec=\bv0 .
\label{eq:accel}
\end{equation}
Wave decay converts wave pseudomomentum into Eulerian current momentum while leaving the instantaneous Lagrangian transport $D\bv v$ unchanged. For a flat bottom and $f=0$, integrating \eqref{eq:Dv_mom} under periodic or vanishing far-field fluxes gives conservation of
\begin{equation}
\bv P
=\int D\bv v\dd\bv x
=\int(D\bv u+\bv p)\dd\bv x
\label{eq:P}
\end{equation}
during both conservative evolution and wave decay.

In a radiation-stress formulation evolving $D\bv v=D\bv u+\bv p$, the decay force does not appear in the total-momentum equation because it transfers momentum internally between $\bv p$ and $D\bv u$ \citep{LHS64,LRM07}. The dissipative pseudomomentum rule of \citet{Buhler00} determines the curl of this force at leading order, which is the part that generates vorticity. A derivation through the vorticity equation determines only the curl of $\bv F/D$. The accompanying irrotational part can be absorbed in the Bernoulli function. Giving the whole of the lost pseudomomentum $\bv F=\int\kk\DN\dd\kk$ to the current, including its irrotational part, is an additional assumption of the present free-surface model. Once the current is specified to receive all of the lost pseudomomentum, the energy law determines the bath input.

\subsection{Eulerian-Doppler energy conservation and dissipative balance}
\label{sec:bath}

We first consider the chosen model ($\lambda=0$), with resolved wave-current energy density $\mathcal E_0=E_c+E_{\rm int}+I_E$, wave frequency $\omega_0=\sigma+\kk\cdot\bv u$, and Bernoulli function $\Pi_{{\rm VF},0}=B+W_h$.

\begin{hprop}{prop:H0}
{Eulerian-Doppler energy conservation and wave-decay balance}
Consider the Eulerian-Doppler system \eqref{eq:AUMB}, with $\omega_0=\sigma+\kk\cdot\bv u$ and $\Pi_0$ given by \eqref{eq:Pi0}.
\begin{list}{}{\setlength{\leftmargin}{2em}\setlength{\labelwidth}{1.6em}\setlength{\labelsep}{0.4em}}
\item[(a)] \textit{Conservative energy law.} If $\DN=0$ and $\bv F=\bv0$, the resolved energy density $\mathcal E_0$ satisfies
\begin{equation}
\boxed{
\partial_t\mathcal E_0+\nabla\cdot\bv J_0=0},
\qquad
\bv J_0
=D\bv v(B+W_h)
+\int\omega_0N\nabla_{\kk}\omega_0\dd\kk .
\label{eq:PDE_energy_E0}
\end{equation}
If also $Q_b=0$, the total energy $H_0=\int(\mathcal E_0+e_b)\dd\bv x$, which includes the bath energy, is conserved, $\mathrm dH_0/\mathrm dt=0$, under periodic or vanishing far-field fluxes.
\item[(b)] \textit{Dissipative energy balance.} If wave action is removed at rate $\DN\ge0$ and the force $\bv F=\int\kk\DN\dd\kk$ is applied to the Eulerian current, then
\begin{equation}
\partial_t(\mathcal E_0+e_b)+\nabla\cdot\bv J_0
=-\int\omega_0\DN\dd\kk+\bv v\cdot\bv F+Q_b .
\label{eq:E0_forced}
\end{equation}
The source terms cancel, for each wavevector separately, when
\begin{equation}
Q_b=\int\beta_0\DN\dd\kk,\qquad
\boxed{\beta_0=\omega_0-\kk\cdot\bv v
=\sigma-\kk\cdot\bv s}.
\label{eq:E0_completion}
\end{equation}
With this bath input, $\partial_t(\mathcal E_0+e_b)+\nabla\cdot\bv J_0=0$ and $\mathrm dH_0/\mathrm dt=0$.
\end{list}
\end{hprop}

\noindent\textit{Proof.} Writing $\mathcal E_0$ in terms of the independent variables $(\bv m,D,N)$, the chain rule and the variational derivatives \eqref{eq:H0_derivs} give
\begin{equation}
\partial_t\mathcal E_0
=\bv v\cdot\partial_t(D\bv u)
+\Pi_0\partial_tD
+\int\omega_0\partial_tN\dd\kk .
\label{eq:Ewc_chain}
\end{equation}
The dependence of $\omega_0$ on $\bv m$ and $D$ is already included in the first two terms of \eqref{eq:Ewc_chain}. It must not be differentiated again inside the wave contribution.

Multiplying the action equation by $\omega_0$, integrating over wavevector, and using the vanishing spectral boundary flux gives
\begin{equation}
\int\omega_0\partial_tN\dd\kk
=-\nabla\cdot
\int\omega_0N\nabla_{\kk}\omega_0\dd\kk
-\int\omega_0\DN\dd\kk ,
\label{eq:A_energy_step}
\end{equation}
because the physical-space and wavevector-space transport contributions $\int N(\nabla_{\kk}\omega_0\cdot\nabla\omega_0-\nabla\omega_0\cdot\nabla_{\kk}\omega_0)\dd\kk$ cancel identically. Next take the dot product of the Eulerian momentum equation \eqref{eq:Du_mom}, evaluated at $\lambda=0$, with the Lagrangian current $\bv v$. The Coriolis term performs no work because $\bv v\cdot(\zhat\times\bv v)=0$, and the advection and stretching terms combine by the product rule:
\[
\bv v\cdot
\left[
\nabla\cdot(D\bv v\otimes\bv u)
+D(\nabla\bv v)\cdot\bv u
\right]
=\nabla\cdot
\left[D\bv v(\bv u\cdot\bv v)\right].
\]
Combining this with $\Pi_0\partial_tD=-\Pi_0\nabla\cdot(D\bv v)$ from mass continuity and $\bv u\cdot\bv v+\Pi_0=\Pi_{{\rm VF},0}=B+W_h$ yields
\begin{equation}
\begin{aligned}
\bv v\cdot\partial_t(D\bv u)
+\Pi_0\partial_tD
&=-\nabla\cdot
\left[D\bv v(\bv u\cdot\bv v+\Pi_0)\right]
+\bv v\cdot\bv F\\
&=-\nabla\cdot(D\bv v\Pi_{{\rm VF},0})
+\bv v\cdot\bv F .
\end{aligned}
\label{eq:UM_energy_step}
\end{equation}
Substituting \eqref{eq:A_energy_step} and \eqref{eq:UM_energy_step} into \eqref{eq:Ewc_chain} proves \eqref{eq:PDE_energy_E0} when $\DN=0$ and $\bv F=\bv0$. Including $\partial_te_b=Q_b$ gives \eqref{eq:E0_forced}. Substituting $\bv F=\int\kk\DN\dd\kk$ into \eqref{eq:E0_forced} gives the contribution of a single wavevector $\kk$, $-\omega_0\DN+\bv v\cdot\kk\,\DN+\beta_0\DN$, which vanishes for every wavevector with $\DN>0$ when $\beta_0=\omega_0-\kk\cdot\bv v=\sigma-\kk\cdot\bv s$, proving \eqref{eq:E0_completion}.\unskip~\hfill\(\square\)

The conservative law \eqref{eq:PDE_energy_E0} can be divided among the three parts of $\mathcal E_0$. With $\DN=0$ and $\bv F=\bv0$, the governing equations \eqref{eq:AUMB} give
\begin{subequations}\label{eq:parts}
\begin{align}
&\partial_tE_c+\nabla\cdot(D\bv vB)
=C_{I\to c}+C_{{\rm int}\to c},
\label{eq:parts_c}\\
&\partial_tI_E+\nabla\cdot\int(\kk\cdot\bv u)N\nabla_{\kk}\omega_0\dd\kk
=C_{{\rm int}\to I}-C_{I\to c},
\label{eq:parts_I}\\
&\partial_tE_{\rm int}+\nabla\cdot\Big(\int\sigma N\nabla_{\kk}\omega_0\dd\kk+D\bv vW_h\Big)
=-C_{{\rm int}\to I}-C_{{\rm int}\to c},
\label{eq:parts_int}
\end{align}
\end{subequations}
with the conversion rates
\begin{equation}
\begin{aligned}
C_{{\rm int}\to I}
&=\int N\big[\bv c_g\cdot\nabla(\kk\cdot\bv u)-\bv u\cdot\nabla\sigma\big]\dd\kk
-\bv p\cdot\nabla W_h,\\
C_{I\to c}
&=\bv p\cdot\big[(\bv u\cdot\nabla)\bv u+f\zhat\times\bv u+g\nabla\eta\big]
=-\bv p\cdot(\partial_t\bv u+\nabla W_h),\\
C_{{\rm int}\to c}
&=-D\bv u\cdot\nabla W_h .
\end{aligned}
\label{eq:conversions}
\end{equation}
Here $\nabla$ acts at fixed $\kk$. Each rate appears with opposite signs in two of the three equations, and the sum of \eqref{eq:parts_c} to \eqref{eq:parts_int} is \eqref{eq:PDE_energy_E0}. The rate $C_{{\rm int}\to c}$ is the work of the wave-pressure-head force $-D\nabla W_h$ on the current. The second form of $C_{I\to c}$ follows from \eqref{eq:VF}, because $\bv p\cdot(\zhat\times\bv s)=0$.

In deep water $W_h$ is exponentially small, so $C_{{\rm int}\to c}\simeq0$ and $C_{I\to c}\simeq-\bv p\cdot\partial_t\bv u$. Energy then passes between the waves and the current only through $I_E$. Let the current have speed $V$, horizontal scale $L$, and time scale $T$. The first term of $C_{{\rm int}\to I}$ is of order $c_g|\bv p|V/L$, whereas $C_{I\to c}$ is of order $|\bv p|V/T$. For a current that changes slowly, $T\gg L/c_g$, most of the energy that the intrinsic waves exchange with the current is therefore held in $I_E$, the Doppler part of the wave energy. A steady current gains no energy from the waves. The exchange $C_{{\rm int}\to I}$ then trades $\sigma$ for $\kk\cdot\bv u$ along each ray and keeps $\omega_0$ constant.

For either model ($\lambda\in\{0,1\}$), replacing $(\omega_0,\Pi_0,\Pi_{{\rm VF},0})$ with $(\omega_\lambda,\Pi_\lambda,\Pi_{{\rm VF},\lambda})$ gives the local energy balance
\begin{equation}
\partial_t
\big(E_c+E_{\rm int}+I_E+\lambda E_S+e_b\big)
+\nabla\cdot\bv J_\lambda
=-\int\omega_\lambda\DN\dd\kk
+\bv v\cdot\bv F+Q_b ,
\label{eq:PDE_energy_cons}
\end{equation}
with energy flux $\bv J_\lambda=D\bv v\Pi_{{\rm VF},\lambda}+\int\omega_\lambda N\nabla_{\kk}\omega_\lambda\dd\kk$. Energy conservation for each wavevector separately requires
\begin{equation}
-\omega_\lambda\DN
+\bv v\cdot\kk\,\DN
+\beta_\lambda\DN=0,
\qquad
\beta_\lambda
=\omega_\lambda-\kk\cdot\bv v
=\sigma-(1-\lambda)\kk\cdot\bv s .
\label{eq:Sb}
\end{equation}

Let $\bv U_\omega$ be the velocity used in the Doppler shift and $\bv U_F=\delta H_\lambda/\delta\bv m$ be the velocity that multiplies a momentum source in the energy budget:
\begin{equation}
\beta_\lambda
=\sigma+\kk\cdot(\bv U_\omega-\bv U_F),\qquad
\bv U_\omega=\bv u+\lambda\bv s,\qquad
\bv U_F=\bv v .
\label{eq:twovel}
\end{equation}
Thus $\beta_\lambda$ is the model wave frequency $\omega_\lambda$ measured in the Lagrangian-mean reference frame, which moves with the Lagrangian current $\bv v$. For $\lambda=1$, $\bv U_\omega=\bv U_F=\bv v$ and $\beta_1=\sigma$, as in the Lagrangian-mean shallow-water model of \citet{MaitlandDaviesBuhler23}, in which dissipation reduces the wave energy and leaves the Lagrangian-mean velocity unchanged. The Doppler velocity $\bv U_\omega=\bv v$ is then the barotropic counterpart of the Lagrangian-mean Doppler shift of \citet{VY26}. For $\lambda=0$, $\bv U_\omega=\bv u$, and $\bv U_F=\bv v$, giving $\beta_0=\sigma-\kk\cdot\bv s$.

Under a Galilean transformation $\bv x'=\bv x-\bv U_0t$, both $\bv U_\omega$ and $\bv U_F$ shift by $-\bv U_0$, so $\omega_\lambda$ and $\kk\cdot\bv v$ each change by $-\kk\cdot\bv U_0$ while $\beta_\lambda$ remains unchanged. At fixed $(N,D)$, $\beta_\lambda$ is also independent of the Eulerian current $\bv u$.

\begin{figure}[tbp]
\centering
\includegraphics[width=\textwidth]{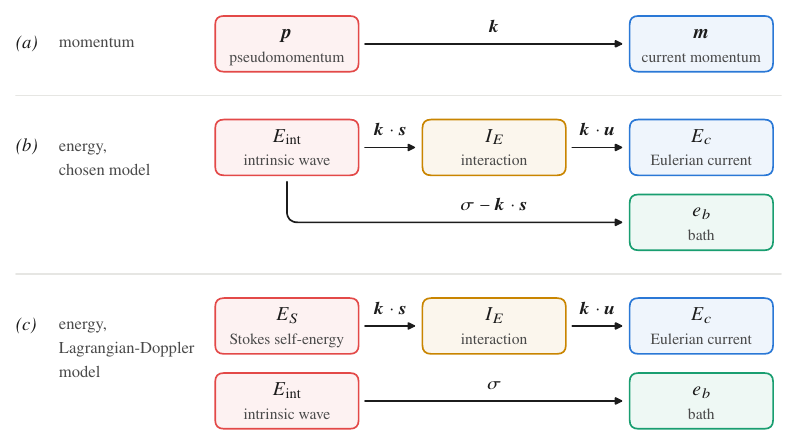}
\caption{Transfers of momentum and energy during wave decay. Each label is the amount transferred per unit of lost wave action, so that the transfer rate is the label multiplied by \(\DN\) and integrated over \(\kk\). An arrow points in the direction of the transfer when its label is positive. (\textit{a}) Momentum in both models. The lost wave pseudomomentum enters the current momentum \(\bv m=D\bv u\). (\textit{b}) Energy in the chosen model (\(\lambda=0\)). The intrinsic wave energy loses \(\sigma\). Of this, \(\kk\cdot\bv s\) enters the interaction energy \(I_E=\bv u\cdot\bv p\) and the bath receives \(\beta_0=\sigma-\kk\cdot\bv s\). The interaction energy passes \(\kk\cdot\bv u\) to the Eulerian current energy. (\textit{c}) Energy in the Lagrangian-Doppler model (\(\lambda=1\)). The Stokes self-energy supplies \(\kk\cdot\bv s\), and the bath receives the full intrinsic loss \(\beta_1=\sigma\). In (\textit{b}) and (\textit{c}) the arrows into and out of \(I_E\) are the two terms of \eqref{eq:IE_split}, and the net tendencies are those of \eqref{eq:complete_source}.}
\label{fig:transaction}
\end{figure}

Applying the decay tendencies \eqref{eq:ploss_first} to \eqref{eq:accel} at fixed $D$ gives the decay tendency of each part of the energy:
\begin{equation}
\begin{gathered}
\frac{\mathrm dE_{\rm int}}{\mathrm dt}\Big|_{\rm dec}
=-\int\sigma\DN\dd\kk,\qquad
\frac{\mathrm dE_c}{\mathrm dt}\Big|_{\rm dec}
=\bv u\cdot\bv F,\\
\frac{\mathrm dI_E}{\mathrm dt}\Big|_{\rm dec}
=(\bv s-\bv u)\cdot\bv F,\qquad
\frac{\mathrm dE_S}{\mathrm dt}\Big|_{\rm dec}
=-\bv s\cdot\bv F,\\
\frac{\mathrm de_b}{\mathrm dt}\Big|_{\rm dec}
=Q_b
=\int\sigma\DN\dd\kk
-(1-\lambda)\bv s\cdot\bv F .
\end{gathered}
\label{eq:complete_source}
\end{equation}
Here the interaction-energy tendency splits into two contributions,
\begin{equation}
\frac{\mathrm dI_E}{\mathrm dt}\Big|_{\rm dec}
=\bv u\cdot\partial_t\bv p\dec
+\partial_t\bv u\dec\cdot\bv p
=-\bv u\cdot\bv F+\bv s\cdot\bv F .
\label{eq:IE_split}
\end{equation}
The first term, $-\bv u\cdot\bv F$, is the interaction energy removed together with the lost action. It cancels the kinetic energy gained by the current, $\dot E_c\dec=\bv u\cdot\bv F$. The second term, $\bv s\cdot\bv F$, arises because the current accelerates while wave pseudomomentum remains. The current and interaction energies together therefore change at the rate
\[
\partial_t(E_c+I_E)\dec=\bv s\cdot\bv F .
\]
For $\lambda=0$, energy conservation therefore requires $Q_b=\int\sigma\DN\dd\kk-\bv s\cdot\bv F$. For $\lambda=1$, the additional tendency $\dot E_S\dec=-\bv s\cdot\bv F$ cancels this change. The kinetic energy of the Lagrangian current, $\tfrac12D|\bv v|^2=\tfrac12D|\bv u|^2+I_E+E_S$, is then unchanged during decay, and the full intrinsic loss enters the bath. Figure~\ref{fig:transaction} shows these transfers for the two models.

In the weak-wave regime, $\kk\cdot\bv s<\sigma$ over bounded wavevector support and hence $\beta_0>0$. The PDE energy identity itself does not require this inequality. Positivity enters only in the metric-bracket representation of Appendix~\ref{sec:structure} (Proposition~\ref{prop:exist}).

\subsection{Uniqueness of the decay sources and other recipients of momentum}
\label{sec:unique}

\begin{hprop}{prop:unique}
{Uniqueness of the wave-decay sources for each wavevector}
Let $\DN(\kk)\ge0$ be a prescribed spectral action-loss rate. Make three assumptions for each wavevector. The action loss is accompanied by no source of mass and no transfer of action, momentum, or energy to other wavevectors. The Eulerian momentum $\bv m$ receives all of the lost wave pseudomomentum. The bath receives the remaining energy. For one spectral component, write the source densities as
\begin{equation}
\Sigma_N(\kk)=-\DN,\qquad
\bv\Sigma_{\bv m}(\kk),\qquad
\Sigma_\eta(\kk)=0,\qquad
\Sigma_b(\kk).
\label{eq:firsttwo}
\end{equation}
Conservation of horizontal momentum and of the model energy $H_\lambda$, with $\lambda\in\{0,1\}$, for each wavevector separately then gives uniquely
\begin{equation}
\boxed{
(\Sigma_N,\bv\Sigma_{\bv m},\Sigma_b)
=\DN\,(-1,\kk,\beta_\lambda).}
\label{eq:unique}
\end{equation}
Integrating these sources over wavevector gives \eqref{eq:sources} and \eqref{eq:sources_lambda}.
\end{hprop}

\noindent\textit{Proof.} For one wavevector component, conservation of horizontal momentum requires $\bv\Sigma_{\bv m}+\kk\Sigma_N=\bv0$. Since $\Sigma_N=-\DN$, this condition fixes $\bv\Sigma_{\bv m}=\kk\DN$. The corresponding model-energy tendency is $\omega_\lambda\Sigma_N+\bv v\cdot\bv\Sigma_{\bv m}+\Sigma_b$. Setting it to zero gives $\Sigma_b=(\omega_\lambda-\kk\cdot\bv v)\DN=\beta_\lambda\DN$. Both sources are therefore determined, with no free parameter. Requiring conservation for each wavevector separately excludes transfers between wavevectors whose total vanishes. For example, a function $\bv r(\kk)$ with $\int\bv r\dd\kk=\bv0$ could be added to the momentum source, but the bath source would then have to contain $-\bv v\cdot\bv r(\kk)$. Such exchanges between wavevectors are excluded by assumption.\unskip~\hfill\(\square\)

If something other than the current also receives momentum, the same reasoning applies with additional terms. Suppose that the bottom takes up part of the lost pseudomomentum through a density-normalised bottom drag stress $\bv\tau_{\rm bot}$ (with units $[\bv\tau_{\rm bot}]=\mathrm{m^2\,s^{-2}}$) and stores no mechanical energy. The current then receives $\bv F-\bv\tau_{\rm bot}$ and the bath receives the additional power $\bv v\cdot\bv\tau_{\rm bot}$:
\[
Q_b
=\int\beta_\lambda\DN\dd\kk
+\bv v\cdot\bv\tau_{\rm bot}.
\]
A surface roller is the aerated, overturning region that a breaking crest carries shoreward. A roller can be included as an intermediate reservoir, which receives momentum and energy from the waves and passes them to the current and the bath \citep{Svendsen84,Uchiyama10}. Once equations for the roller are specified, conservation of momentum and energy again determines how the lost wave momentum and energy are divided.

\subsection{Circulation and potential vorticity}
\label{sec:vorticity}

The decay force that enters the energy balance also determines the non-conservative circulation and potential-vorticity sources. Taking the horizontal curl of the vortex-force equation \eqref{eq:VF} gives
\[
\partial_t\zeta
+\nabla\cdot\big[(\zeta+f)\bv v\big]
=\zhat\cdot\nabla\times\frac{\bv F}{D}.
\]
Combining this relation with mass continuity yields
\begin{equation}
D\left(\partial_t+\bv v\cdot\nabla\right)q_{\rm pv}
=\zhat\cdot\nabla\times\frac{\bv F}{D},
\qquad
q_{\rm pv}=\frac{\zeta+f}{D}.
\label{eq:pv}
\end{equation}
Hence $q_{\rm pv}$ is conserved following the Lagrangian current $\bv v$ when $\bv F=\bv0$ and is generated wherever $\nabla\times(\bv F/D)\ne\bv0$.

Let $\Gamma(C)=\oint_C\bv u\cdot\mathrm d\bv l$ be the Eulerian circulation around a closed horizontal contour $C$, and let $A(C)$ be the enclosed area. For a material loop $C_L(t)$ transported by $\bv v$, integrating \eqref{eq:VF} gives
\begin{equation}
\frac{\mathrm d}{\mathrm dt}
\left[\Gamma(C_L(t))+fA(C_L(t))\right]
=\oint_{C_L(t)}
\frac{\bv F}{D}\cdot\mathrm d\bv l .
\label{eq:circ_L}
\end{equation}
Following $\bv v$, the rate of change of $\Gamma$ is $\oint[\partial_t\bv u+(\bv v\cdot\nabla)\bv u+(\nabla\bv v)\cdot\bv u]\cdot\mathrm d\bv l$. By \eqref{eq:U}, with $\Pi_\lambda$ in place of $\Pi_0$ for either model, the gradient $\nabla\Pi_\lambda$ integrates to zero around the loop, and the Coriolis term gives $-f\,\mathrm dA/\mathrm dt$. Only the decay force remains. In the absence of wave decay, the absolute Eulerian circulation is therefore conserved around loops moving with the Lagrangian current. This remains true during conservative wave capture \citep{BuhlerMcIntyre05}.

For a fixed Eulerian loop $C_E$, potential vorticity may be advected across the boundary. The circulation balance becomes
\begin{equation}
\frac{\mathrm d}{\mathrm dt}\Gamma(C_E)
=-\oint_{C_E}
Dq_{\rm pv}\,
(\bv v\cdot\hat{\bv n})\dd s
+\oint_{C_E}
\frac{\bv F}{D}\cdot\mathrm d\bv l ,
\label{eq:circ_E}
\end{equation}
where $\hat{\bv n}=(\mathrm d\bv l\times\zhat)/|\mathrm d\bv l|$ is the outward unit normal and $\dd s=|\mathrm d\bv l|$. The first term is the advective flux of potential vorticity through the fixed contour. The second is the circulation generated directly by wave decay.

For a narrow-band packet (\S\,\ref{sec:averages}) centred at wavevector $\kk_c$ with action-loss rate $\DN=d(\bv x)\delta(\kk-\kk_c)$, the decay force is $\bv F=d(\bv x)\kk_c$. Because $\kk_c$ is the gradient of the wave phase, $\nabla\times\kk_c=\bv0$, and the material potential-vorticity source is
\[
\frac{1}{D}
\zhat\cdot
\left[
\nabla\left(\frac dD\right)\times\kk_c
\right].
\]
The source vanishes when $d/D$ varies only along the direction of propagation. Variation along the wave crests gives sources of opposite sign at the two ends of a finite breaking region, which is how short-crested breaking produces a pair of counter-rotating vortices \citep{McIntyreNorton90,Peregrine98,Buhler00}.

\section{Barotropic wave decay and wave-driven inertial oscillations}
\label{sec:inertial}

A horizontally uniform barotropic state removes spatial transport and refraction, allowing the decay transfers derived in \S\,\ref{sec:conservation} to be followed exactly in time, first without rotation and then during wave-driven inertial oscillations \citep{Hasselmann70,VY26}.

\subsection{Exact decay in a non-rotating horizontally uniform barotropic flow}
\label{sec:column}

Set $f=0$ and assume horizontal uniformity. With $\eta(0)=0$, mass continuity gives $\eta(t)=0$ and $D=h$. Consider discrete wave components with wavevectors $\kk_j$, intrinsic frequencies $\sigma_j=(g|\kk_j|\tanh|\kk_j|h)^{1/2}$, and linear action-decay rates $\gamma_j\ge0$:
\[
N(\kk,t)
=\sum_jn_j(t)\delta(\kk-\kk_j),
\qquad
\DN
=\sum_j\gamma_jn_j(t)\delta(\kk-\kk_j).
\]
All spatial derivatives vanish in \eqref{eq:AUMB}. Integrating the action, momentum, and bath source equations \eqref{eq:sources} and \eqref{eq:complete_source} gives the exact barotropic solution
\begin{equation}
\begin{gathered}
n_j(t)=n_j(0)\mathrm e^{-\gamma_jt},
\qquad
L_j(t)=n_j(0)-n_j(t),\\
h\bv u(t)
=h\bv u(0)+\sum_j\kk_jL_j(t),\qquad
h\bv s(t)
=h\bv s(0)-\sum_j\kk_jL_j(t),\qquad
h\bv v(t)
=h\bv v(0),\\
e_b(t)-e_b(0)
=\sum_j\sigma_jL_j(t)
-(1-\lambda)\big[E_S(0)-E_S(t)\big],\qquad
E_S(t)=\frac{|\bv p(t)|^2}{2h},
\end{gathered}
\label{eq:slab}
\end{equation}
where $L_j(t)$ is the cumulative action removed from component $j$. Thus the lost pseudomomentum is converted into Eulerian current momentum while the Lagrangian transport $h\bv v$ remains fixed.

For the same decay, the two models give different bath energies:
\[
e_b^{(1)}(t)-e_b(0)
=\sum_j\sigma_jL_j(t),\qquad
e_b^{(0)}(t)-e_b(0)
=\sum_j\sigma_jL_j(t)
-\big[E_S(0)-E_S(t)\big].
\]

In the Lagrangian-Doppler model ($\lambda=1$) the bath receives the full intrinsic loss. In the chosen model ($\lambda=0$) it receives less by $E_S(0)-E_S(t)$, which is the amount by which $E_c+I_E=\tfrac12h|\bv v(0)|^2-E_S(t)$ has increased. For a single wave train that decays completely, the two final bath gains therefore differ by
\[
\frac{e_b^{(1)}(\infty)-e_b^{(0)}(\infty)}
{E_{\rm int}(0)}
=
\frac{E_S(0)}{E_{\rm int}(0)}
=
\frac12\frac{\kk\cdot\bv s(0)}{\sigma},
\]
which is the $O(\epsilon^2)$ relative correction in \eqref{eq:ES}. If the Eulerian current is initially at rest, $E_S(0)$ is exactly the kinetic energy that the current has acquired when the decay is complete.

The bath energy of the chosen model is not always the smaller of the two. Consider two opposing wave packets, $\kk_2=-\kk_1$, with equal initial action $\hat n$ but unequal decay rates, $\gamma_1>\gamma_2$.
The Stokes drift is zero initially and then grows in the direction of the more slowly damped packet. The decay force opposes it, so that $\bv s\cdot\bv F<0$, until $t=\ln(\gamma_1/\gamma_2)/(\gamma_1-\gamma_2)$. After that time $\bv s\cdot\bv F>0$ and the Stokes drift decays. At every time $t>0$, $e_b^{(0)}(t)-e_b^{(1)}(t)=E_S(t)>0$. Both models approach the same final bath energy $2\sigma_1\hat n$ once the two packets have decayed completely.

During decay the action decreases, the Eulerian current changes, and the Lagrangian current stays the same. The bath energy grows. For a single wave train the Stokes drift also decreases, and the bath energy grows more in the Lagrangian-Doppler model, by $E_S(0)-E_S(t)$.

\subsection{Wind-generated inertial motion followed by wave decay}
\label{sec:hasselmann_osc}

With planetary rotation ($f\ne0$) in a horizontally uniform barotropic flow, the total-momentum equation \eqref{eq:Dv_mom} reduces to
\begin{equation}
\partial_t(h\bv v)
=-f\zhat\times h\bv v
\label{eq:inertial}
\end{equation}
whenever the wave-decay process conserves momentum within the water column. Such decay therefore changes how the total momentum is divided between the Eulerian current and the Stokes transport, without altering the inertial oscillation of the Lagrangian transport.

\begin{figure}[tbp]
\centering
\includegraphics[width=\textwidth]
{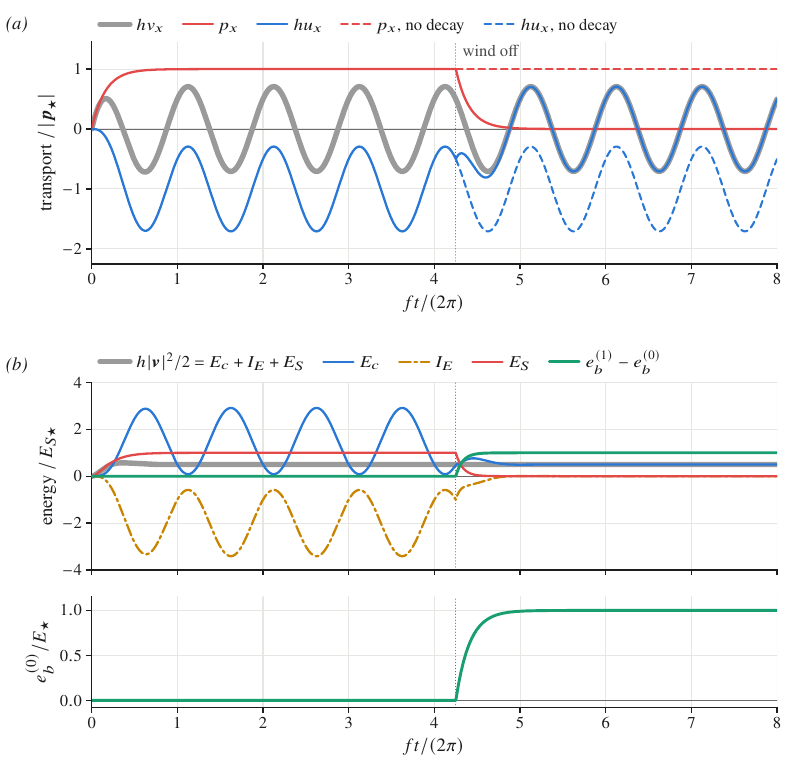}
\caption{Wind-driven inertial motion followed by wave decay, with $\alpha=f$ and $ft_{\rm off}/(2\pi)=4.25$ (vertical dotted line). (\textit{a}) Wave pseudomomentum and the Lagrangian and Eulerian $x$-transports, normalised by $|\bv p_\star|$. Solid curves: the waves decay after the wind stops, and the decay force $\bv F=-\partial_t\bv p$ acts on the current. Dashed curves: the waves do not decay after the wind stops. The Lagrangian transport $hv_x$ is the same in both cases. (\textit{b}) Upper panel: current kinetic energy $E_c$, interaction energy $I_E$, Stokes self-energy $E_S$, and the kinetic energy of the Lagrangian current $\tfrac12h|\bv v|^2=E_c+I_E+E_S$. The panel also shows the difference between the bath energies of the two models, $e_b^{(1)}-e_b^{(0)}=E_S(t_{\rm off})-E_S(t)$ \eqref{eq:inertial_bath_difference}. All are normalised by $E_{S\star}=|\bv p_\star|^2/(2h)$. Lower panel: bath energy $e_b^{(0)}$ of the chosen model, normalised by $E_\star$. For $E_{S\star}/E_\star=0.002$, the bath energy $e_b^{(1)}$ of the Lagrangian-Doppler model differs from it by at most $0.002E_\star$.}
\label{fig:hasselmann}
\end{figure}

To illustrate this result, we consider wind-driven wave growth from rest, followed by wind switch-off and wave decay following the construction of \citet{Hasselmann70} and \citet[\S\,5]{VY26} (Figure~\ref{fig:hasselmann}). Over $0\le t<t_{\rm off}$, the wind is represented by the idealised wave source $\partial_tN=\alpha(N_\star-N)$ with $\alpha>0$, and there is no direct wind stress on the current ($\bv F=\bv0$). The wave pseudomomentum grows as $\bv p(t)=\bv p_\star(1-\mathrm e^{-\alpha t})$ toward $\bv p_\star=\int\kk N_\star\dd\kk$, which is aligned with the $x$-axis, and the intrinsic energy grows toward $E_\star=\int\sigma N_\star\dd\kk$. Since $\partial_t(h\bv u)+f\zhat\times(h\bv v)=\bv0$, the Lagrangian transport satisfies
\begin{equation}
\partial_t(h\bv v)
+f\zhat\times(h\bv v)
=\partial_t\bv p
=\alpha\bv p_\star\mathrm e^{-\alpha t},
\qquad
0\le t<t_{\rm off}.
\label{eq:growth_stage}
\end{equation}
With zero initial transport, the exact complex solution is
\begin{equation}
h(v_x+\ii v_y)
=\frac{\alpha|\bv p_\star|}
{\alpha-\ii f}
\left(\mathrm e^{-\ii ft}-\mathrm e^{-\alpha t}\right),
\qquad
0\le t\le t_{\rm off}.
\label{eq:growth_exact}
\end{equation}
For $\alpha t\gg1$, the Lagrangian-transport oscillation approaches the amplitude $\mathcal A_{\rm grow}=\alpha|\bv p_\star|/\sqrt{\alpha^2+f^2}$, while $h\bv u=h\bv v-\bv p$ oscillates around the anti-Stokes value $-\bv p_\star$ \citep{Hasselmann70,VY26}.

At $t=t_{\rm off}$, the wind is removed and the waves decay with $\DN=\alpha N$, so that $\bv p(t)=\bv p(t_{\rm off})\mathrm e^{-\alpha(t-t_{\rm off})}$ for $t\ge t_{\rm off}$. The lost pseudomomentum is transferred to the current, $\bv F=-\partial_t\bv p=\alpha\bv p$, so that $\bv F$ balances the wave-pseudomomentum loss in $h\bv v=h\bv u+\bv p$ (solid curves in Figure~\ref{fig:hasselmann}\textit{a}). The Lagrangian transport therefore continues the inertial oscillation set at wind switch-off, with amplitude
\begin{equation}
\mathcal A_{\rm off}(t_{\rm off})
=\frac{\alpha|\bv p_\star|}
{\sqrt{\alpha^2+f^2}}
\left[
1+\mathrm e^{-2\alpha t_{\rm off}}
-2\mathrm e^{-\alpha t_{\rm off}}
\cos(ft_{\rm off})
\right]^{1/2},
\label{eq:finite_growth_amplitude}
\end{equation}
as $h\bv u(t)\to h\bv v(t)$.

Set $e_b(t_{\rm off})=0$ (Figure~\ref{fig:hasselmann}\textit{b}). During the decay, $E_c+I_E=\tfrac12h|\bv v(t_{\rm off})|^2-E_S(t)$, so the bath energy of the chosen model is
\[
e_b^{(0)}(t)
=
E_{\rm int}(t_{\rm off})-E_{\rm int}(t)
-\big[E_S(t_{\rm off})-E_S(t)\big],
\]
which conserves $E_c+E_{\rm int}+I_E+e_b^{(0)}$. For the Lagrangian-Doppler comparison model, $e_b^{(1)}(t)=E_{\rm int}(t_{\rm off})-E_{\rm int}(t)$, and hence
\begin{equation}
e_b^{(1)}(t)-e_b^{(0)}(t)
=E_S(t_{\rm off})-E_S(t).
\label{eq:inertial_bath_difference}
\end{equation}

If the waves do not decay after the wind stops (dashed curves in Figure~\ref{fig:hasselmann}\textit{a}), the pseudomomentum remains $\bv p(t_{\rm off})$ and the Eulerian transport oscillates about $-\bv p(t_{\rm off})$. The Lagrangian transport is the same with and without decay. Wave decay therefore changes only how the oscillating momentum is divided between the current and the waves.

Wind generates the waves and drives an inertial oscillation, whose amplitude approaches $\mathcal A_{\rm grow}$. After the wind stops, the waves decay and leave an inertial oscillation of the current with finite energy $E_c$. The bath energy increases, and its final increase is greater in the Lagrangian-Doppler model, by $E_S(t_{\rm off})$.

\FloatBarrier

\section{Planar-beach balances}
\label{sec:beach}

We next apply the chosen model to a steady planar beach. We recover the classical leading-order balances for offshore set-down, surf-zone set-up, and wave-driven alongshore currents \citep{LHS62,LHS64,LH70}. We then compare the bath input with the work done on the alongshore current. The laws for wave breaking ($\DN$) and current bottom drag ($\bv\tau_{\rm bot}$) must be specified by physical parameterisations. For analytical estimates we assume that, inside the surf zone, breaking keeps the wave height at a fixed fraction of the local depth, $H_w=\gamma_{\rm br}D$, where $\gamma_{\rm br}$ is the breaker index \citep{LHS64,LH70,ThorntonGuza83}. This assumption determines $\DN$, which is given in \eqref{eq:beachDN}.

\subsection{Cross-shore balance, set-down, and set-up}
\label{sec:beachsetting}

Let $x$ point shoreward and $y$ alongshore on an alongshore-uniform beach ($\partial_y=0$) with shoaling rest depth $h(x)$ and total depth $D(x)=h(x)+\eta(x)$. The equations \eqref{eq:AUMB} are unchanged. In the flux-form total-momentum equation \eqref{eq:Dv_mom}, the pressure force exerted by the sloping bottom appears through
\[
gD\nabla\eta
=
\nabla\left(gh\eta+\tfrac12g\eta^2\right)
-g\eta\nabla h.
\]
The WKB approximation requires $1/(\kappa\ell)\ll1$, where $\ell=D/\alpha_D$ and $\alpha_D=-\partial_xD$. For a weak-current shallow-water wave with $\kappa\simeq\sigma/\sqrt{gD}$,
\[
\frac{1}{\kappa\ell}
\simeq
\frac{\alpha_D}{\sigma\sqrt{D/g}}
\propto D^{-1/2}.
\]
For the $8\,\mathrm{s}$ example below, with $\alpha_D=0.0163$, this parameter increases from about $0.05$ at the breaking depth $D_{\rm br}=2\,\mathrm m$ to about $0.2$ at $D=0.1\,\mathrm m$. The WKB approximation is therefore adequate near breaking but not in the innermost swash region.

Spectral wave models distribute breaking over a finite surf-zone width \citep{ThorntonGuza83,Uchiyama10,Kumar12}. For analytical estimates we use instead the classical idealisation of \citet{LH70}, with a single breaking position $x_{\rm br}$ at which the total depth is $D_{\rm br}$. There is no breaking offshore of $x_{\rm br}$ ($\DN=0$), and shoreward of it breaking keeps $H_w=\gamma_{\rm br}D$. This idealisation gives the set-up, the total depth, the dissipation, and the alongshore current in closed form (\S\S\,\ref{sec:beachsetting} and \ref{sec:beachcurrent}). The bath input and the work done on the alongshore current can then be compared analytically.

Incident waves enter through the offshore boundary and supply action, energy, and pseudomomentum fluxes. For a narrow-band wave train with action density $\mathcal N=\int N\dd\kk$ and wavevector $\kk=(k_x,k_y)$, the ray equations and the action equation \eqref{eq:A} reduce in a steady, alongshore-uniform state to
\begin{equation}
k_y=\text{constant},\qquad
\omega_0=\sigma+\kk\cdot\bv u=\text{constant},\qquad
\frac{\mathrm d}{\mathrm dx}\big[(c_{g,x}+u_x)\mathcal N\big]=-\int\DN\dd\kk .
\label{eq:beachrays}
\end{equation}
On a weak current, the first two give Snell's law $\sin\theta/c=\mathrm{constant}$, with $c=\sqrt{gD}$ and wave incidence angle $\theta$.
The third gives the action-loss rate explicitly. For the narrow-band wave train $\DN=d(x)\,\delta(\kk-\kk_c)$, with $\kk_c(x)$ the local wavevector, and
\begin{equation}
d(x)=\int\DN\dd\kk=-\frac{\mathrm d}{\mathrm dx}\big[(c_{g,x}+u_x)\mathcal N\big],\qquad
\mathcal N=\frac{E_{\rm int}}{\sigma}=\frac{gH_w^2}{8\sigma}.
\label{eq:beachDN}
\end{equation}
Offshore of the break point the action flux is constant and $d=0$. In the surf zone $H_w=\gamma_{\rm br}D$ fixes $\mathcal N$, and \eqref{eq:beachDN} then gives $d$ in terms of the local depth and its slope. The decay force and the intrinsic dissipation are $\bv F=d\,\kk_c$ and $\mathcal D=\int\sigma\DN\dd\kk=\sigma d$. In shallow water, on a weak current and at small incidence angle, $c_{g,x}\simeq c$ and
\begin{equation}
\mathcal D\simeq-\partial_x(E_{\rm int}c)=\tfrac5{16}\gamma_{\rm br}^2\alpha_Dc^3,
\label{eq:beachD}
\end{equation}
with $E_{\rm int}=\tfrac18g\gamma_{\rm br}^2D^2$ and $\alpha_D=-\partial_xD$.

In the steady state, mass continuity $\partial_x(Dv_x)=0$ and zero shoreline volume flux give $v_x=0$, so the shoreward Stokes transport is balanced by the offshore Eulerian undertow $u_x=-s_x$. The cross-shore component of the vortex-force equation \eqref{eq:VF} is then
\begin{equation}
g\,\partial_x\eta
=\frac{F_x}{D}
-\partial_xW_h
+(\zeta+f)v_y
-\partial_x
\left(
\tfrac12|\bv u|^2-\tfrac12\lambda|\bv s|^2
\right).
\label{eq:setupbalance}
\end{equation}
Here $W_h$ is the wave-pressure head \eqref{eq:Wh_def}, $\zeta=\partial_xu_y$ and $v_y=u_y+s_y$, so that $\zeta v_y-\partial_x(\tfrac12u_y^2)=s_y\partial_xu_y$. When this product, the Coriolis term, and the quadratic Stokes terms are small, the leading balance reduces to
\begin{equation}
g\,\partial_x\eta
\simeq
\frac{F_x}{D}-\partial_xW_h.
\label{eq:leading_setupbalance}
\end{equation}

\medskip\noindent\textit{Offshore set-down.}\enskip Before breaking ($x<x_{\rm br}$), $\DN=F_x=0$, and integrating $g\,\partial_x\eta=-\partial_xW_h$ from an offshore reference where $\eta,W_h\to0$ gives
\begin{equation}
\widehat{\eta}(x)
=-\frac{W_h}{g}
=-\frac1g
\int
\frac{\kappa\sigma N}{\sinh(2\kappa D)}
\dd\kk
=-\frac{\langle|\bv u'_w(-h)|^2\rangle}{2g}.
\label{eq:setdown_explicit}
\end{equation}
For a monochromatic wave train, $\widehat{\eta}=-E_{\rm int}\kappa/[g\sinh(2\kappa D)]$. In shallow water this becomes
\[
\widehat{\eta}
\simeq-\frac{E_{\rm int}}{2gD}
=-\frac{H_w^2}{16D},
\]
which is the classical wave set-down \citep{LHS62,LHS64}.

\medskip\noindent\textit{Surf-zone set-up.}\enskip Inside the surf zone ($x>x_{\rm br}$), consider a narrow-band, nearly normally incident shallow-water wave train, neglecting current and Doppler corrections and using $c_g\simeq c=\sqrt{gD}$ and $W_h\simeq E_{\rm int}/(2D)$. With intrinsic wave-energy dissipation rate $\mathcal D=\int\sigma\DN\dd\kk$, $F_x\simeq(k_x/\sigma)\mathcal D\simeq\mathcal D/c$ and $\mathcal D\simeq-\partial_x(E_{\rm int}c)$, \eqref{eq:leading_setupbalance} yields
\begin{equation}
\begin{aligned}
gD\,\partial_x\eta
&=F_x-D\,\partial_xW_h\\
&=-\partial_xE_{\rm int}
-\frac{E_{\rm int}}{2D}\partial_xD
-D\,\partial_x
\left(\frac{E_{\rm int}}{2D}\right)\\
&=-\partial_x\left(\tfrac32E_{\rm int}\right)
=-\partial_xS_{xx}.
\end{aligned}
\label{eq:setup}
\end{equation}
This recovers the shallow-water radiation-stress balance with $S_{xx}=E_{\rm int}+DW_h=\tfrac32E_{\rm int}$ \citep{LHS64}. For $H_w=\gamma_{\rm br}D$ and $E_{\rm int}=\tfrac18g\gamma_{\rm br}^2D^2$, \eqref{eq:setup} gives $\partial_x\eta=-(3\gamma_{\rm br}^2/8)\partial_xD$, or
\[
\partial_x\eta
=
-\frac{3\gamma_{\rm br}^2/8}
{1+3\gamma_{\rm br}^2/8}
\partial_xh,
\]
whose magnitude is approximately $19\%$ of the opposing bottom slope for $\gamma_{\rm br}=0.78$ (Figure~\ref{fig:beach}\textit{a}). On the planar beach the total depth in the surf zone is therefore linear, $D=D_{\rm br}-\alpha_D(x-x_{\rm br})$, with $\alpha_D=\alpha_h/(1+3\gamma_{\rm br}^2/8)$ for bottom slope $\alpha_h=-\partial_xh$.

\subsection{Alongshore forcing, current bottom drag, and vorticity}
\label{sec:beachcurrent}

With $v_x=0$ and $\partial_y=0$, the vortex-force and Coriolis terms $\zeta\zhat\times\bv v$ and $f\zhat\times\bv v$ are directed cross-shore. For a narrow-band shallow-water wave with $k_y/\sigma=(\sin\theta)/c$, the alongshore Eulerian-current equation and the alongshore decay force reduce to
\begin{equation}
\partial_tu_y=\frac{F_y}{D},\qquad
F_y
=\frac{k_y}{\sigma}\mathcal D
=\frac{\sin\theta}{c}\mathcal D,
\label{eq:longshore}
\end{equation}
recovering the classical breaking-wave acceleration of the alongshore current \citep{LH70,MRL04,McW26}. Taking a cross-shore derivative gives the vorticity source
\begin{equation}
\partial_t\zeta
=\partial_x\left(\frac{F_y}{D}\right),
\qquad
\zeta=\partial_xu_y.
\label{eq:beachpv}
\end{equation}
A rapid change in $F_y/D$ across the breaking position creates a shear layer in the alongshore current. In practice this layer is smoothed by broadband breaking and lateral mixing \citep{LH70,ThorntonGuza83,Uchiyama10}, and on barred beaches it is augmented by alongshore depth variations \citep{BuhlerJacobson01}.

Reaching a steady alongshore current requires an external momentum sink. Introducing the density-normalised current bottom drag stress $\bv\tau_{\rm bot}$ ($[\bv\tau_{\rm bot}]=\mathrm{m^2\,s^{-2}}$), the alongshore balance becomes
\begin{equation}
\partial_tu_y
=\frac{F_y-\tau_{{\rm bot},y}}{D},
\label{eq:longshore_drag}
\end{equation}
which yields $\tau_{{\rm bot},y}=F_y$ at steady state.

\subsection{Surf-zone energy transfer and bath input}
\label{sec:beachenergy}

For the chosen model ($\lambda=0$) with $\bv F=\int\kk\DN\dd\kk$, the bath input from wave decay is
\[
Q_b^{(0)}
=
\int(\sigma-\kk\cdot\bv s)\DN\dd\kk
=
\mathcal D-\bv s\cdot\bv F.
\]
The bath input is smaller than the intrinsic dissipation by $\bv s\cdot\bv F$, which is positive for the narrow-band shoreward-propagating wave field considered here.

For a shallow-water monochromatic wave train in the surf zone, where $H_w=\gamma_{\rm br}D$,
\begin{equation}
\frac{\bv s\cdot\bv F}{\mathcal D}
=
\frac{\kk\cdot\bv s}{\sigma}
=
\frac18\left(\frac{H_w}{D}\right)^2
=
\frac{\gamma_{\rm br}^2}{8}.
\label{eq:beachks}
\end{equation}
A monochromatic wave with $H_w=\gamma_{\rm br}D$ gives $\gamma_{\rm br}^2/8=7.6\%$ for $\gamma_{\rm br}=0.78$. This percentage is the imbalance that the energy budget of the chosen model would have if the bath received the whole intrinsic loss $\mathcal D$. For real waves the correction $\bv s\cdot\bv F$ is of the same order as the fourth-order terms of the wave energy that the model omits (\S\,\ref{sec:intro}). A narrow-band random wave field with root-mean-square height $H_{\rm rms}$ has $E_{\rm int}=\tfrac18gH_{\rm rms}^2$, so \eqref{eq:beachks} holds with $H_w$ replaced by $H_{\rm rms}$. It gives $1.5\%$ of $\mathcal D$ for $H_{\rm rms}/D=0.35$. These percentages are comparable in magnitude with the alongshore-current work fractions calculated below.

The difference $\bv s\cdot\bv F=s_xF_x+s_yF_y$, dominated at small $\theta$ by $s_xF_x$, and the work done on the alongshore current are different terms in the energy budget. We compare their sizes. The power of the decay force is $\bv v\cdot\bv F$. Because $v_x=0$, the work on the undertow, $u_xF_x=-s_xF_x$, cancels $s_xF_x$, leaving $\bv v\cdot\bv F=v_yF_y=(u_y+s_y)F_y$. The rate of gain of alongshore Eulerian kinetic energy is $u_yF_y$. For the narrow-band wave train considered here, the ratio of $\bv v\cdot\bv F$ to the intrinsic dissipation is
\begin{equation}
\frac{\bv v\cdot\bv F}{\mathcal D}
=
\frac{\kk\cdot\bv v}{\sigma}
=
\frac{k_yv_y}{\sigma}
=
\frac{\sin\theta}{c}v_y.
\label{eq:work_fraction}
\end{equation}

At leading order, neglecting Doppler corrections of order $|u_x|/c$ from the undertow, the dissipation is $\mathcal D=\tfrac5{16}\gamma_{\rm br}^2\alpha_Dc^3$ \eqref{eq:beachD} and the alongshore decay force is $F_y=(\sin\theta/c)\mathcal D$. We take the linearised current bottom drag stress $\tau_{{\rm bot},y}=(2/\pi)C_{\rm drag}u_{\rm orb}u_y$, where $u_{\rm orb}=\tfrac12\gamma_{\rm br}c$ is the amplitude of the wave orbital velocity at the bottom. Balancing the two gives the classical alongshore current scale \citep{LH70}
\[
u_y
=
\frac{5\pi}{16}
\frac{\gamma_{\rm br}\alpha_D}{C_{\rm drag}}
c\sin\theta.
\]
The ratio $s_y/u_y=2\gamma_{\rm br}C_{\rm drag}/(5\pi\alpha_D)$ does not depend on the angle, and it is $0.061$ for the parameters below. At breaking onset the alongshore-current work, as a fraction of the dissipation, is
\begin{equation}
\frac{u_yF_y}{\mathcal D}\Big|_{\rm br}
=
\frac{5\pi}{16}
\frac{\gamma_{\rm br}\alpha_D}{C_{\rm drag}}
\sin^2\theta_{\rm br},
\label{eq:LH_work_ratio}
\end{equation}
and the power of the decay force is $v_yF_y=(1+s_y/u_y)\,u_yF_y$.

\begin{figure}[!htbp]
\centering
\includegraphics[width=\textwidth]{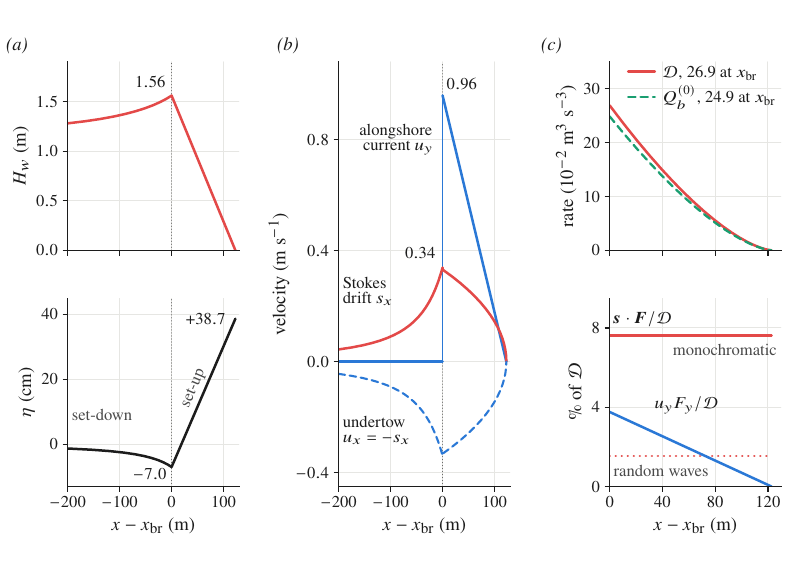}
\caption{Leading-order planar-beach balances for an $8\,\mathrm{s}$ wave train on a $1/50$ slope, with $D_{\rm br}=2\,\mathrm m$, $\gamma_{\rm br}=0.78$, $\theta_{\rm br}=10^\circ$, and $C_{\rm drag}=0.01$. The vertical dotted line marks the breaking position $x=x_{\rm br}$, and the curves end at the shoreline, $x-x_{\rm br}=D_{\rm br}/\alpha_D=123\,\mathrm m$. Offshore of $x_{\rm br}$ the curves use the finite-depth dispersion relation, and in the surf zone the leading-order shallow-water expressions of \S\S\,\ref{sec:beachsetting} to \ref{sec:beachenergy}. (\textit{a}) Wave height $H_w$ (upper panel) and mean free-surface elevation $\eta$ (lower panel), showing offshore set-down \eqref{eq:setdown_explicit} and surf-zone set-up \eqref{eq:setup}. (\textit{b}) Alongshore current $u_y$, shoreward Stokes drift $s_x$, and the compensating Eulerian undertow $u_x=-s_x$, for which $v_x=0$. (\textit{c}) Upper panel: intrinsic wave-energy dissipation $\mathcal D$ and the bath input of the chosen model $Q_b^{(0)}=\mathcal D-\bv s\cdot\bv F$ in the surf zone. Lower panel: percentages of $\mathcal D$. The fraction $\bv s\cdot\bv F/\mathcal D$ \eqref{eq:beachks}, by which the bath input is smaller than $\mathcal D$, is $7.6\%$ for a monochromatic wave with $H_w=\gamma_{\rm br}D$ (solid line). It is $1.5\%$ for a narrow-band random wave field with $H_{\rm rms}/D=0.35$ (dotted line). The leading-order Eulerian alongshore-current work $u_yF_y/\mathcal D$ \eqref{eq:LH_work_ratio} is $3.8\%$ at breaking onset and decreases shoreward with $\sin^2\theta\propto D$.}
\label{fig:beach}
\end{figure}

As an illustration, take $C_{\rm drag}=0.01$, $\gamma_{\rm br}=0.78$, $\theta_{\rm br}=10^\circ$, a bottom slope of $1/50$, and a breaking depth $D_{\rm br}=2\,\mathrm m$. The slope of the total depth including set-up is then $\alpha_D=0.0163$, and the leading-order calculation gives $u_y\simeq0.96\,\mathrm{m\,s^{-1}}$ (Figure~\ref{fig:beach}\textit{b}) and $s_y\simeq0.058\,\mathrm{m\,s^{-1}}$.
The corresponding work fractions at breaking onset are $u_yF_y/\mathcal D\simeq3.8\%$ (Figure~\ref{fig:beach}\textit{c}) and $v_yF_y/\mathcal D\simeq4.0\%$. These values follow from the assumed linear bottom drag. Broadband breaking and lateral mixing would change the current. Because shallow-water refraction gives $\sin^2\theta\propto D$, the alongshore-current work fraction decreases toward the shoreline, whereas $\bv s\cdot\bv F/\mathcal D=\gamma_{\rm br}^2/8$ for a monochromatic wave is constant across the surf zone.

The current bottom drag also adds energy to the bath (\S\,\ref{sec:unique}): in the steady alongshore balance $\tau_{{\rm bot},y}=F_y$, this input is $v_yF_y$, in addition to the wave-decay input $Q_b^{(0)}=\mathcal D-\bv s\cdot\bv F$. The bath input does not enter the cross-shore or alongshore momentum balances.

Two limits of these estimates should be noted. The ratio \eqref{eq:beachks} is exact for a monochromatic wave in the shallow-water limit. At the breaking depth $\kappa D=0.36$, and the factor $\kappa D/\tanh(\kappa D)$ of \eqref{eq:size} raises the ratio to $7.9\%$. The neglected Doppler correction $|u_x|/c=s_x/c$ is itself about $\gamma_{\rm br}^2/8$, so that $\mathcal D$ and $Q_b^{(0)}$ in Figure~\ref{fig:beach}\textit{c} are leading-order values. The current is also depth-uniform. In a surf zone the breaking force acts near the surface, above the undertow, and the bath input then contains a further term, a few per cent of $\mathcal D$, that depends on where the lost pseudomomentum enters the water column \citep{LM26b}.

On the planar beach the waves shoal without loss offshore of the break point and set the mean surface down by $W_h/g$. In the surf zone breaking removes action and keeps the wave height a fixed fraction of the depth. It sets the mean surface up towards the shore, and the alongshore decay force drives the alongshore current against bottom drag. The Eulerian undertow returns the Stokes transport, so the Lagrangian current has no cross-shore component. The bath receives the intrinsic dissipation $\mathcal D$ less $\bv s\cdot\bv F$, and $\bv s\cdot\bv F/\mathcal D=\gamma_{\rm br}^2/8$ for a monochromatic wave in shallow water. Near breaking this is comparable to the work done on the alongshore current, which decreases towards the shore.

\FloatBarrier

\section{Discussion and conclusions}
\label{sec:discussion}

This paper has two results for the Eulerian-Doppler model, and both follow from the interaction energy $I_E=\bv u\cdot\bv p$. First, without wave decay the model conserves energy locally, with energy density $E_c+E_{\rm int}+I_E$ and flux $\bv J_0$ (Proposition~\ref{prop:H0}a). Second, removing action changes the energy by $\omega_0$ per unit action, and adding momentum $\delta\bv m$ to the current changes it by $\bv v\cdot\delta\bv m$. Giving all of the lost wave pseudomomentum locally to the current therefore leaves only one possible energy input to the bath,
\[
Q_b=\int\beta_0\DN\dd\kk,\qquad
\beta_0=\omega_0-\kk\cdot\bv v
=\sigma-\kk\cdot\bv s
\]
(Propositions~\ref{prop:H0}b and \ref{prop:unique}). In the Lagrangian-Doppler comparison model, whose energy also contains the Stokes self-energy $E_S$, the bath input is $\beta_1=\sigma$. The difference $-\kk\cdot\bv s$ has no fixed sign for a spectrum. For two opposing wave packets that decay at different rates, the chosen model ($\lambda=0$) gives the bath more energy than the comparison model ($\lambda=1$) at intermediate times (\S\,\ref{sec:column}).

The horizontally uniform examples (\S\,\ref{sec:inertial}) show that wave decay changes how the momentum is divided between the current and the waves, while the Lagrangian transport is unchanged. The planar-beach calculation (\S\,\ref{sec:beach}) recovers the classical leading-order set-down, set-up, and alongshore-current balances. It also shows that $\bv s\cdot\bv F$, by which the bath input is smaller than the intrinsic dissipation, can be comparable to the work done on the alongshore current.

The result applies to weakly nonlinear waves, depth-uniform currents, slow horizontal modulation, and local transfer of the lost wave pseudomomentum to the current. Within the chosen model, the force on the current due to wave decay and the energy input to the bath cannot be prescribed independently. Our focus here is on Eulerian phase-averaged wave-current interaction because this frame is better suited to both computational simulations and the analysis of measurements. Coupled wave-current models such as COAWST and NEMO-WAVEWATCH~III evolve the Eulerian current together with a wave-action equation whose Doppler shift uses that current. In these models the momentum and energy transfers are specified in different parts of the model, the wave-current coupling and the turbulence closure \citep{CraigBanner94,Terray96,Uchiyama10,Kumar12,Breivik15,Couvelard20}. Their energetic consistency can be checked against the rule derived here. Giving the lost pseudomomentum $\bv F=\int\kk\DN\dd\kk$ to the current, together with the conserved energy of the model, determines the bath input. The prescribed spectral loss $\DN$ is unchanged, and it gives the bath $(\sigma-\kk\cdot\bv s)\DN$ per wavevector. A dissipative bracket that conserves the energy and the momentum and raises the bath entropy exists only when this input is positive (Proposition~\ref{prop:exist}), which is a second condition on such closures.

In the chosen model, the bath energy does not act back on the waves or the current, and we do not model what becomes of it. $Q_b$ is therefore not, by itself, a complete source term for a turbulent-kinetic-energy equation: such an equation must also account for Reynolds-stress shear work, Stokes production, transport, mixing, and dissipation \citep{SuzukiFoxKemper16}.

The restriction to a barotropic model is the main limitation here. The rule for the bath input nevertheless has a form that does not depend on it. If a wave-current model conserves an energy $H$, and the lost pseudomomentum is added to a momentum variable $\bv m$ for which $\delta H/\delta\bv m=\bv U_F$, the bath receives
\[
\beta_H
=
\frac{\delta H}{\delta N}
-\kk\cdot\bv U_F
\]
per unit of lost action. In the chosen model $\bv U_F=\delta H_0/\delta\bv m=\bv v$. For $H=H_1$ this rule follows from the forced energy balance of \citet{VY26} when their momentum source equals the lost pseudomomentum. In a vertically resolved model \citep{MRL04,Uchiyama10,McW22,VY26}, $\delta H/\delta N$ contains a depth-weighted Doppler shift and $\bv U_F$ is the Lagrangian current weighted by the vertical profile of the momentum deposition.
A companion paper \citep{LM26b} carries out this extension for the three-dimensional, stratified Boussinesq equations under a free surface. Energy conservation for every state there fixes the weight of the Doppler shift as the vertical profile of the Stokes drift, and the deposition profile remains a closure choice. The bath input is then $\omega-\kk\cdot\bv U_F$ per unit of lost action, and in the barotropic limit it reduces to $\sigma-\kk\cdot\bv s$.

In summary, we have shown that the chosen barotropic model, in which the Doppler shift uses the Eulerian current, conserves energy locally in the absence of wave decay. We have also shown that, when decaying waves give their pseudomomentum to the current, energy conservation determines the energy input to the unresolved motions, which is $\sigma-\kk\cdot\bv s$ per unit of lost action. The interaction energy $I_E=\bv u\cdot\bv p$ links the two results.

\backsection[Acknowledgements]

\backsection[Funding]{This study was conducted in the framework of the project Numerical Modelling of Radionuclides Dispersion in the United Arab Emirates Environment (MORAD-2). G.L. and M.R.A.S. would like to thank the UAE Federal Authority for Nuclear Regulation for the funds provided to support this study. This research was funded by the Emirates Nuclear Technology Center (KU-ENTC), a collaboration amongst Khalifa University of Science and Technology, Emirates Nuclear Energy Company and the Federal Authority for Nuclear Regulation. G.L. and M.R.A.S. also acknowledge financial support from Khalifa University.}
\backsection[Declaration of interests]{The authors report no conflict of interest.}

\backsection[Author ORCIDs]{G. Liu, https://orcid.org/0000-0003-2546-8024; J. C. McWilliams, https://orcid.org/0000-0002-1237-5008; M. R. Al Shehhi, https://orcid.org/0000-0003-1468-5875}

\appendix
\renewcommand{\theprop}{A.\arabic{prop}}
\setcounter{prop}{0}

\section{Poisson and metric bracket structure}
\label{sec:structure}

This appendix writes the equations of the main text with a Poisson bracket for the conservative terms and a metric bracket for the decay terms \citep{Morrison84,Morrison86,Grmela97,Ottinger05}. The results of the main text do not depend on it. All horizontal and phase-space integrations by parts use the boundary conditions stated in \S\,\ref{sec:state}.

\subsection{Poisson representation of the conservative equations}
\label{sec:poisson}

With $\DN=0$, $\bv F=\bv0$, and $Q_b=0$, either model ($\lambda\in\{0,1\}$) can be written as $\dot{\cF}=\{\cF,H_\lambda\}$ for every differentiable functional $\cF[\bv m,D,N,e_b]$, with Poisson bracket
\begin{equation}
\begin{aligned}
\{\cF,\cG\}
={}&-\int
\Big[
\bv m\cdot[\cF_{\bv m},\cG_{\bv m}]
+D\big(
\cF_{\bv m}\cdot\nabla\cG_D
-\cG_{\bv m}\cdot\nabla\cF_D
\big)
\Big]\dd\bv x\\
&+\int fD\,
\zhat\cdot
\big(\cF_{\bv m}\times\cG_{\bv m}\big)\dd\bv x
+\iint N\,
[\cF_N,\cG_N]_{\bv x\kk}
\dd\kk\dd\bv x .
\end{aligned}
\label{eq:bracket}
\end{equation}
Here subscripts denote functional derivatives, $(\cF_{\bv m},\cF_D,\cF_N)=(\delta\cF/\delta\bv m,\delta\cF/\delta D,\delta\cF/\delta N)$, and
\[
[\bv a,\bv b]
=\bv a\cdot\nabla\bv b-\bv b\cdot\nabla\bv a,\qquad
[a,b]_{\bv x\kk}
=\nabla_{\bv x}a\cdot\nabla_{\kk}b
-\nabla_{\kk}a\cdot\nabla_{\bv x}b .
\]
The first two integrals in \eqref{eq:bracket} form the rotating shallow-water Lie-Poisson bracket for $(\bv m,D)$ \citep{Shepherd90}, and the third is the canonical wave-ray bracket for $N$ \citep{GjajaHolm96,Morrison98}. The rotation term may equivalently be obtained from the non-rotating bracket by introducing the canonical momentum $\bv M=\bv m+D\bv R$, with $\nabla\times\bv R=f\zhat$. Each of the two parts is a Poisson bracket, and because they act on different state variables, their sum is also antisymmetric and satisfies the Jacobi identity.

Substituting the variational derivatives \eqref{eq:derivs}, namely $H_{\lambda,\bv m}=\bv v$, $H_{\lambda,D}=\Pi_\lambda$, and $H_{\lambda,N}=\omega_\lambda$, into $\dot{\cF}=\{\cF,H_\lambda\}$ reproduces the conservative equations \eqref{eq:A} to \eqref{eq:M}. The same bracket applies to both values of $\lambda$, which enter only through $H_\lambda$. Antisymmetry immediately gives energy conservation, $\dot H_\lambda=\{H_\lambda,H_\lambda\}=0$. For a flat bottom and $f=0$, the total horizontal momentum $\bv P=\int(\bv m+\bv p)\dd\bv x$, interpreted componentwise, generates simultaneous horizontal translations of the current and wave fields:
\[
\{\cF,\bv P\}
=
-\int
\left(
\cF_{\bv m}\cdot\nabla\bv m
+\cF_D\nabla D
\right)\dd\bv x
-\iint
\cF_N\nabla_{\bv x}N
\dd\kk\dd\bv x ,
\]
so invariance of $H_\lambda$ under spatial translations gives $\{\bv P,H_\lambda\}=\bv0$, recovering \eqref{eq:P}. Because $e_b$ does not enter \eqref{eq:bracket}, any functional of $e_b$ is a Casimir invariant. The other Casimir invariants are the total mass $\int D\dd\bv x$ (or $\int\eta\dd\bv x$ on an unbounded domain), the phase-space action integrals $\iint\Psi(N)\dd\kk\dd\bv x$ and the potential-vorticity integrals $\int D\Phi(q_{\rm pv})\dd\bv x$, for smooth functions $\Psi$ and $\Phi$. Conservative Hamiltonian evolution therefore preserves total wave action and the material distribution of potential vorticity.

\subsection{Bath entropy and the metric bracket}
\label{sec:entropy}

Let the bath entropy be
\begin{equation}
S=\int S_b(e_b,\bv x)\dd\bv x,
\qquad
\frac{\partial S_b}{\partial e_b}
=\frac{1}{T_b(e_b,\bv x)},
\qquad
0<T_b(e_b,\bv x)<\infty ,
\label{eq:entropy}
\end{equation}
where $T_b(e_b,\bv x)$ is a positive function that plays the role of a temperature for the bath. It need not be a molecular thermodynamic temperature. Because $S$ depends only on $e_b$, it is a Casimir of the Poisson bracket, $\{S,\cG\}=0$.

For one spectral component, write the decay sources of Proposition~\ref{prop:unique} as $\DN\bv\xi$, with $\bv\xi=(-1,\kk,\beta_\lambda)$ in the local variables $(N,\bv m,e_b)$. For any differentiable functional $\cF$, define
\begin{equation}
c_{\cF}(\bv x,\kk)
=-\mathrm d\cF[\bv\xi]
=
\frac{\delta\cF}{\delta N}
-\kk\cdot\frac{\delta\cF}{\delta\bv m}
-\beta_\lambda
\frac{\delta\cF}{\delta e_b},
\label{eq:cF}
\end{equation}
giving $\dot{\cF}\dec=-\iint\DN c_{\cF}\dd\kk\dd\bv x$. Evaluating \eqref{eq:cF} for $H_\lambda$, $\bv P$, and $S$ yields
\begin{equation}
c_{H_\lambda}=\omega_\lambda-\kk\cdot\bv v-\beta_\lambda=0,\qquad
c_{\bv P}=\kk-\kk=\bv0,\qquad
c_S=-\frac{\beta_\lambda}{T_b}.
\label{eq:cHPS}
\end{equation}

When $\beta_\lambda>0$ wherever $\DN>0$ (with $\DN T_b/\beta_\lambda$ integrable over the region where $\DN>0$), the symmetric bilinear form
\begin{equation}
(\cF,\cG)
=
\iint
\frac{\DN T_b}{\beta_\lambda}\,
c_{\cF}c_{\cG}
\dd\kk\dd\bv x
\label{eq:metric}
\end{equation}
(with zero integrand where $\DN=0$) is positive semidefinite and satisfies $(\cF,S)=-\iint\DN c_{\cF}\dd\kk\dd\bv x=\dot{\cF}\dec$, where $T_b$ cancels from the physical source tendencies. By \eqref{eq:cHPS}, the metric bracket satisfies the degeneracy and entropy-production relations
\begin{equation}
(H_\lambda,\cF)=0,\qquad
(\bv P,\cF)=\bv0,\qquad
\dot S
=(S,S)
=
\iint
\frac{\beta_\lambda\DN}{T_b}
\dd\kk\dd\bv x
\ge0.
\label{eq:certificate}
\end{equation}

\subsection{When is a positive metric representation possible?}
\label{sec:positive}

The rank-one construction \eqref{eq:metric} is available when $\beta_\lambda>0$. This condition is also necessary for any finite symmetric positive-semidefinite metric bracket driven by the bath entropy alone.

\begin{hprop}{prop:exist}
{Existence of a positive-semidefinite metric bracket}
Consider one spectral component $(\bv x,\kk)$ with $0<\DN<\infty$, $0<T_b<\infty$, and finite $\kk$ and $\beta_\lambda$. A finite symmetric positive-semidefinite bilinear form $\mathcal M$ that \textup{(i)} generates the decay source $\DN\bv\xi$ from the bath entropy \eqref{eq:entropy}, \textup{(ii)} conserves $H_\lambda$ and \textup{(iii)} conserves total horizontal momentum exists if and only if $\beta_\lambda>0$.
\end{hprop}

\noindent\textit{Proof.} In the local state space $(N,\bv m,e_b)$, $\mathrm dS=(0,\bv0,1/T_b)$. If $\mathcal M$ generates $\DN\bv\xi$ from $\mathrm dS$, then for every local functional $\cF$,
\begin{equation}
\mathcal M(\mathrm d\cF,\mathrm dS)
=\DN\,\mathrm d\cF[\bv\xi].
\label{eq:metric_generation_local}
\end{equation}
Setting $\cF=S$ gives
\begin{equation}
\mathcal M(\mathrm dS,\mathrm dS)
=\frac{\DN\beta_\lambda}{T_b}.
\label{eq:metric_entropy_local}
\end{equation}
If $\beta_\lambda<0$, then $\mathcal M(\mathrm dS,\mathrm dS)<0$, violating positive semidefiniteness. If $\beta_\lambda=0$, then $\mathcal M(\mathrm dS,\mathrm dS)=0$, and the Cauchy-Schwarz inequality for a positive-semidefinite form gives
\[
|\mathcal M(\chi,\mathrm dS)|^2
\le
\mathcal M(\chi,\chi)
\mathcal M(\mathrm dS,\mathrm dS)
=0
\]
for every covector $\chi$, contradicting the required action source $\mathcal M(\mathrm dN,\mathrm dS)=-\DN\ne0$.

Conversely, when $\beta_\lambda>0$, the rank-one form
\begin{equation}
\mathcal M(\chi,\chi')
=
\frac{\DN T_b}{\beta_\lambda}
\chi[\bv\xi]\chi'[\bv\xi]
\label{eq:local_rank_one}
\end{equation}
is finite, symmetric, and positive semidefinite, satisfies $\mathcal M(\chi,\mathrm dS)=\DN\,\chi[\bv\xi]$, and annihilates $\mathrm dH_\lambda$ and $\mathrm d\bv P$ by \eqref{eq:cHPS}.\unskip~\hfill\(\square\)

A positive-semidefinite metric bracket therefore requires $\beta_\lambda>0$ wherever $\DN>0$, whereas the energy identity of the main text does not. For the Lagrangian-Doppler model ($\lambda=1$), $\beta_1=\sigma>0$ for every nonzero wavevector. For the Eulerian-Doppler model ($\lambda=0$), $\beta_0=\sigma-\kk\cdot\bv s>0$ whenever $\kk\cdot\bv s<\sigma$ where $\DN>0$, which holds within the weak-wave regime $\kk\cdot\bv s/\sigma=O(\epsilon^2)$ over bounded wavevector support.

\subsection{Combined conservative and dissipative evolution}
\label{sec:complete}

The complete metriplectic evolution \citep{Morrison86} is
\begin{equation}
\dot{\cF}
=
\{\cF,H_\lambda\}
+(\cF,S),
\label{eq:full}
\end{equation}
with mutual degeneracy relations
\begin{equation}
\{S,\cF\}=0,\qquad
(H_\lambda,\cF)=0,\qquad
(\bv P,\cF)=\bv0
\qquad
\text{for every }\cF.
\label{eq:compat}
\end{equation}
Equation~\eqref{eq:full} therefore reproduces \eqref{eq:AUMB} to \eqref{eq:sources_lambda}, conserves $H_\lambda$, and, through $(\bv P,\cF)=\bv0$, transfers momentum between the waves and the current without changing their sum. Conservation of the spatially integrated momentum $\bv P$ by the full evolution requires, in addition, a translationally invariant conservative system ($f=0$ over a flat bottom with periodic or vanishing far-field momentum fluxes). If $\beta_\lambda>0$ wherever $\DN>0$, the full evolution also satisfies $\dot S=(S,S)\ge0$.

\end{document}